\documentclass[11pt,a4paper]{article}
\usepackage[margin=27mm,top=26mm,bottom=28mm]{geometry}
\usepackage[T1]{fontenc}
\usepackage{lmodern}
\usepackage{amsmath,amssymb,amsthm,mathtools}
\usepackage{microtype,booktabs,tabularx,graphicx,placeins}
\usepackage{tikz}
\usetikzlibrary{arrows.meta,positioning}
\usepackage{xcolor,enumitem}
\definecolor{navy}{HTML}{183B53}
\definecolor{jade}{HTML}{006858}
\usepackage[unicode,colorlinks=true,linkcolor=navy,citecolor=jade,urlcolor=jade,bookmarksnumbered=true]{hyperref}
\hypersetup{pdftitle={A \unichar{"0398}(log k) Worst-Case Gap Between Network Coding and Fractional Routing in Undirected Multiple-Unicast Networks},pdfkeywords={network coding, fractional routing, undirected multiple unicast, Li-Li conjecture, Theta(log k)}}
\setlist{itemsep=2pt,topsep=5pt}
\allowdisplaybreaks[2]
\numberwithin{equation}{section}
\newtheorem{theorem}{Theorem}[section]
\newtheorem{corollary}[theorem]{Corollary}
\newtheorem{proposition}[theorem]{Proposition}
\newtheorem{lemma}[theorem]{Lemma}
\theoremstyle{definition}

\theoremstyle{remark}

\newcommand{\flow}{R_{\mathrm{flow}}}
\newcommand{\codecap}{C_{\mathrm{code}}}
\newcommand{\linearcap}{C_{\mathrm{lin}}}
\newcommand{\field}{\mathbb F}
\newcommand{\SL}{\mathrm{SL}}
\newcommand{\rk}{\operatorname{rank}}
\newcommand{\paperauthor}{Charles Cao}
\newcommand{\paperemail}{cao@utk.edu}
\author{\paperauthor}
\hypersetup{pdfauthor={\paperauthor}}
\begin{document}
\begin{center}
{\Large\bfseries A $\boldsymbol{\Theta(\log k)}$ Worst-Case Gap Between\\[3pt]
Network Coding and Fractional Routing\\[3pt]
in Undirected Multiple-Unicast Networks\par}
\vspace{7pt}
{\large\paperauthor}\quad\href{mailto:\paperemail}{\texttt{\paperemail}}\par
\vspace{4pt}
{\color{navy}\small\sffamily December 23, 2026}
\end{center}
\begin{abstract}
In 2004, Li and Li conjectured that network coding cannot outperform
fractional routing for multiple unicast in undirected networks.
Zhang, Li and Li recently refuted the conjecture, as did Braverman
and He independently. Together with an earlier amplification theorem
of Braverman, Garg and Schvartzman, these results show that the
advantage can exceed any constant. How large can it be for $k$
independent unicast pairs?

We show that the worst-case ratio of coding capacity to fractional
routing rate is $\Theta(\log k)$, matching the classical upper bound
from multicommodity flow--cut theory. For every sufficiently large $k$,
we construct a simple connected undirected network with shared unit
edge capacities and $2k$ distinct terminal leaves. On this network,
the cut bound and the zero-error linear coding capacity over
$\field_{4096}$ are both one, whereas the maximum common rate of
fractional routing is $O(1/\log k)$. A fixed field and linear
operations therefore suffice to achieve the largest order of
advantage possible even for nonlinear codes. An end-to-end,
unconditional formal proof of the main theorem has also been
verified in Lean~4 using only the three standard logical axioms.
\end{abstract}
\section{Introduction}\label{sec:intro}

Suppose that each of $k$ senders has an independent message for a
different receiver. A router may split a message across as many paths
as it likes. Can an intermediate vertex do better by mixing messages
destined for different receivers? In 2004, Li and Li conjectured that
on an undirected network the answer was no~\cite{lili}. In one of the
counterexamples of Zhang, Li and Li~\cite[Theorem IV.1]{zll}, the answer is yes by
a factor of $538/537$: on the same network with 42 sessions, coding
has capacity one and fractional routing has rate $537/538$.
Braverman and He~\cite{bh} independently obtained a strict separation.

The small size of a particular advantage is deceptive. Braverman,
Garg and Schvartzman~\cite{bgs} had already shown how to amplify any
strict separation into an unbounded one. Thus no constant factor can
rescue the conjecture. Yet for $k$ sessions the advantage cannot exceed
$O(\log k)$, by the cut bound for coding and the multicommodity
flow--cut theorem~\cite{ar}. Zhang, Li and Li~\cite{zll} ask whether
this logarithmic bound can be attained.

\paragraph{The answer is yes, even for linear codes.}
Let $\rho(k)$ be the supremum, over instances with $k$ sessions, of the
ratio of coding capacity to maximum concurrent fractional flow.
Write $\rho_{\mathrm{lin},4096}(k)$ for the corresponding supremum with
linear codes over the fixed field $\field_{4096}$. For absolute constants
$c,C>0$ and all sufficiently large $k$, we obtain
\[
  \underbrace{c\log k\ \le\ \rho_{\mathrm{lin},4096}(k)}_{\text{construction}}
       \ \le\ \rho(k)\ \underbrace{\vphantom{\rho_{\mathrm{lin},4096}(k)}
       \le\ C\log k}_{\text{cut and flow bounds}} .
\]
The lower bound holds with unit demands and unit edge capacities shared
between directions. It determines the order of growth, not the best
constant.

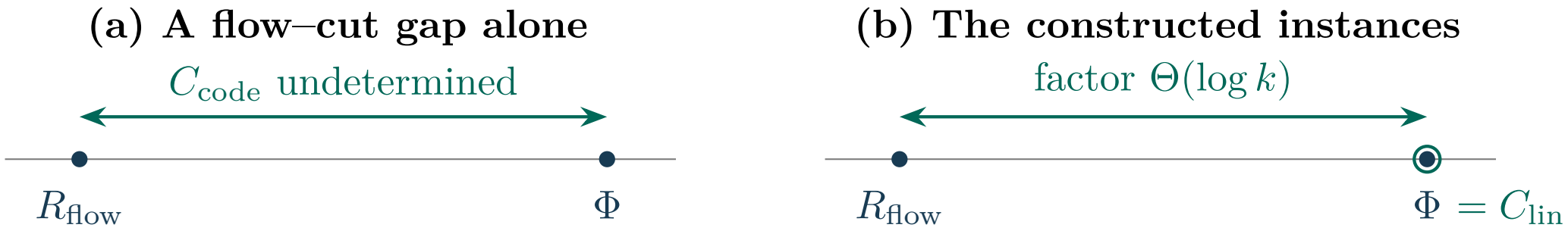
\begin{figure}[ht]
\centering
\begin{tikzpicture}[x=1cm,y=1cm,>=Stealth,font=\small]
\foreach \offset in {0,7.15}{
 \begin{scope}[xshift=\offset cm]
  \draw[thin,gray] (0,0)--(5.85,0);
  \fill[navy] (.65,0) circle (2pt) node[below=4pt] {$\flow$};
  \fill[navy] (5.25,0) circle (2pt) node[below=4pt] {$\Phi$};
 \end{scope}}
\node at (2.9,1.15) {\textbf{(a) A flow--cut gap alone}};
\draw[<->,thick,jade] (.65,.37)--node[above] {$\codecap$ undetermined} (5.25,.37);
\node at (10.05,1.15) {\textbf{(b) The constructed instances}};
\draw[<->,thick,jade] (7.8,.37)--node[above] {factor $\Theta(\log k)$} (12.4,.37);
\draw[thick,jade] (12.4,0) circle(3.2pt);
\node[below=4pt,anchor=north west,jade] at (12.52,0) {$=\linearcap$};
\end{tikzpicture}
\caption{\textbf{The code attains the cut bound where routing loses a
logarithmic factor.} Positions are schematic. In (a) the inequalities
alone do not specify the coding rate. In (b) the terminal cuts and a
linear protocol determine it exactly as a supremum.}
\label{fig:gap}
\end{figure}

\paragraph{Why a large flow--cut gap is not enough.}
Write $\Phi$ for the least capacity of a cut per separated pair.
The ratio of coding to routing factors as
\[
 \frac{\codecap}{\flow}
   =\frac{\codecap}{\Phi}\,\frac{\Phi}{\flow}.
\]
A large second factor leaves the first almost unconstrained. Coding
might be just as far below the cut bound as routing is. Our construction
makes the first factor one and the second logarithmic on the
\emph{same} instance (Figure~\ref{fig:gap}).

\paragraph{How to pay for exact recovery.}
Consider a network with $R$ input symbols and intended receivers at
distance at least $L$ from their respective senders. A unit of
fractional flow for every pair consumes at least $RL$ units of edge
capacity. We seek an exact linear protocol using only $O(R)$ scalar
transmissions in a batch, with $L$ of order $\log R$.
Start with a graph of large girth. Remove some edges and ask one
end of each missing edge to send a symbol to the other. Any short
detour would have closed a short cycle. Local polynomial interpolation
along the remaining edges can deliver mixtures of the symbols,
but sending each correction along a separate long path would
cost the very factor we hope to gain.

The useful measure of an imperfect transfer is the \emph{rank} of its
difference from the identity. Even an error of rank one can corrupt
every output. Nevertheless, a rank-$h$ discrepancy can be removed at
the cost of at most $2h$ long paths and a second copy of the network,
after giving up at most $2h$ sessions (Section~\ref{sec:repair}).
This reduces the target to a discrepancy of rank $O(R/L)$. No error
is permitted in the final protocol.

Two recursions meet this target. The first groups independent
symbols into packets. Counting the codewords on which two interpolation orders
agree bounds the rank of their discrepancy
(Sections~\ref{sec:graph}--\ref{sec:rank}). A recursive solver inside
the packets removes the leading term at linear cost (Section~\ref{sec:solver}).

How do the vertices reach the solver? Direct links would also give
routing shortcuts. Each copy requests fewer packet transfers than
it has input slots. The second recursion uses smaller groups of
copies to serve these requests (Section~\ref{sec:wiring}).
Giving each transmission its own channel then lets us start a batch
every round (Section~\ref{sec:assembly}). Appendix~\ref{app:lean}
summarizes the end-to-end Lean~4 formalization of the main theorem,
which establishes the same bounds over $\field_{4096}$ without
unproved hypotheses using only the three standard axioms.

\paragraph{Relation to earlier constructions.}
Braverman and He~\cite{bh} use local codes to design their
counterexample. Zhang, Li and Li~\cite{zll} obtain growing advantages
while controlling the maximum degree and girth. The research draft
\cite[Theorem 1]{bss} reports a near-logarithmic lower bound in the
number of vertices under these additional restrictions. For fixed
$0<\varepsilon<1/2$ its stronger bound uses a finite Fourier circuit
estimate and has a $(\log\log |V|)^{1/2+\varepsilon}$ loss.
We also use missing edges and local polynomial interpolation.
Our objective is different: we match the logarithmic bound in the
number of sessions without imposing a maximum degree on the final
network. In particular, the last correction may use a vertex of high
degree. It is not a bounded-fan-in circuit construction.

\section{Model and statements}\label{sec:model}

An instance $I$ consists of a finite connected simple undirected graph
$G=(V,E)$ and $k$ ordered pairs $(s_i,t_i)$ with $s_i\ne t_i$. Each
edge has unit capacity shared by the two directions. Each pair has
unit demand. We permit endpoints to coincide across pairs in the
definition, but our witnesses have $2k$ different terminals.

\paragraph{Coding.}
Fix an alphabet $\mathcal A$ of size at least two. Each source holds
an independent, arbitrary word of $b_0$ symbols for each of its
sessions. A schedule for $T_0$ rounds specifies, in advance, whether
each edge is idle or transmits one symbol in a specified direction
in each round. The symbol is a deterministic function of the sender's
local inputs and the symbols it received in \emph{strictly earlier}
rounds. Local storage and computation are free. Every sink must
recover its prescribed word for every choice of input words. The
common rate is $b_0/T_0$. Write $\codecap(I)$ for the supremum of
these rates over finite alphabets and protocols, and $\linearcap(I;F)$
for the supremum with alphabet the finite field $F$ and linear local
operations, including decoding.

\paragraph{Routing.}
For each pair let $\mathcal P_i$ be its set of simple paths. The
maximum concurrent fractional flow rate $\flow(I)$ is the largest
$\lambda$ for which nonnegative numbers $f_{i,P}$ satisfy
\[
  \sum_{P\in\mathcal P_i}f_{i,P}=\lambda\quad(1\le i\le k),\qquad
  \sum_i\sum_{P\in\mathcal P_i:\ e\in P} f_{i,P}\le1\quad(e\in E).
\]
In particular a route and its reverse compete for capacity. Define
$\rho(k)=\sup_I\codecap(I)/\flow(I)$ over instances with exactly $k$
pairs, and define $\rho_{\mathrm{lin},4096}$ analogously with
$\linearcap(I;\field_{4096})$. The denominator is positive since the
graph is connected. All unmarked logarithms are natural.

\begin{theorem}[Matching lower bound]\label{thm:main}
There are absolute constants $A>0$ and $k_0$ such that for every
integer $k\ge k_0$ there is an instance $I$ whose $2k$ terminals are
distinct leaves, with
\[
  \linearcap(I;\field_{4096})=\codecap(I)=1,\qquad
  \flow(I)\le\frac{A}{\log k}.
\]
\end{theorem}

\begin{corollary}\label{cor:tight}
There are constants $c_1,c_2>0$ such that, for all sufficiently large $k$,
\[
  c_1\log k\le \rho_{\mathrm{lin},4096}(k)\le\rho(k)\le c_2\log k .
\]
\end{corollary}
\begin{proof}
For $S\subseteq V$ let $\delta S$ be its edge boundary and $q(S)$
the number of sessions with exactly one endpoint in $S$. Put
$\Phi=\min_{q(S)>0}|\delta S|/q(S)$. Fix a schedule and a cut. Give
the side $V\setminus S$ all its own inputs and the record of symbols
sent to it across the cut. By induction on rounds, this determines
all its local states, hence all messages sent from $S$ to sinks on
that side. Fixing every other message, the record must distinguish
$|\mathcal A|^{b_0 q_+}$ possibilities if $q_+$ sessions cross in
this direction. Its length is fixed independently of the messages,
so at least $b_0 q_+$ symbols must cross. Repeat for the reverse
direction. Summing and using the shared capacity gives
$b_0q(S)\le T_0|\delta S|$. Thus $\codecap\le\Phi$.

The multicommodity flow--cut theorem~\cite{ar,llr}
gives $\Phi\le c_2\log(k)\flow$ for $k\ge2$. Appendix~\ref{app:flowcut}
includes a proof for our model, allowing repeated pairs.
This proves the upper bound. Theorem~\ref{thm:main} gives
the lower bound with $c_1=1/A$. In its examples a cut isolating
one terminal gives $\Phi\le1$, while the code gives
$1=\codecap\le\Phi$. Thus $\Phi=1$.
\end{proof}

\paragraph{Intermediate computations.}
We construct a batch by specifying physical locations with local
linear operations and an ordered list of scalar transmissions between
distinct locations. A transmission may depend only on data already
available there. Distance is measured in the \emph{undirected} graph
of all these adjacencies, regardless of the order or direction of
the transmissions. Cost counts every transmission, including
repeated uses. The same location may host several inputs or outputs.
Section~\ref{sec:assembly} converts this description into the graph
and schedule of the theorem.

\section{Exact recovery from a low-rank error}\label{sec:repair}

A single unwanted linear combination can contaminate every output.
If all receivers share the same interference, one might try to send
them its value. This requires a broadcast to distant destinations and
may create a short route for many pairs. We instead feed a correction
into a second execution of the original computation. Its existing
transfer distributes the correction where it is needed.

\begin{figure}[ht]
\centering
\includegraphics[width=.94\linewidth]{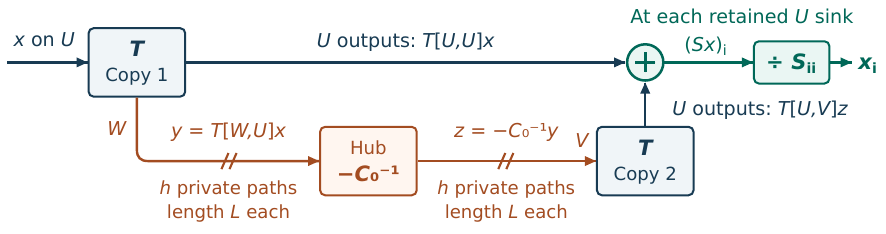}
\caption{\textbf{Two copies turn a low-rank error into local rescaling.}
Beyond the two executions of cost $P$ each, the slashed links
cost $2hL$ transmissions in total. Each represents $h$ private paths
of length $L$. The two outputs meet at each retained
sink, which adds them and divides by $S_{ii}\ne0$.
All unspecified inputs are zero.}
\label{fig:repair}
\end{figure}

\begin{lemma}[Exactification]\label{lem:repair}
Suppose a batch computation over a field has $R$ scalar pairs, transfer
$T=I_R+H$, and cost $P$. Set $h_0=\rk H$. If each designated input
and output are at undirected distance at least an integer $L\ge1$,
there is an exact batch on at least $R-2h_0$ of the pairs, still at
distance at least $L$, of cost at most $2P+2h_0L$.
\end{lemma}
\begin{proof}
Choose disjoint index sets $W,V\subseteq [R]$ of the same size $h$,
maximizing $h$ subject to $C_0=T[W,V]$ being invertible. We allow
the empty block, with zero contribution in subsequent products.
Since $W\cap V=\varnothing$, we have $C_0=H[W,V]$, so $h\le h_0$.
Put $U=[R]\setminus(W\cup V)$ and consider
\begin{equation}\label{eq:schur}
 S=T[U,U]-T[U,V]C_0^{-1}T[W,U].
\end{equation}
This matrix is diagonal. If $i\ne j$ in $U$ had $S_{ij}\ne0$,
adjoining row $i$ and column $j$ to $C_0$ would give disjoint
index sets and a determinant $\det(C_0)S_{ij}\ne0$ in the appended
order, contrary to maximality. Moreover
\[
 H[W\sqcup U,V\sqcup U]=
 \begin{pmatrix}
 C_0 & T[W,U]\\ T[U,V] & T[U,U]-I_U
 \end{pmatrix}.
\]
Block elimination preserves rank, so $h+\rk(S-I_U)\le h_0$.
Every zero diagonal entry of $S$ contributes one to $\rk(S-I_U)$.
At least $R-2h-(h_0-h)=R-h-h_0$ entries of $S$ are nonzero.

Use two disjoint copies of the given computation
(Figure~\ref{fig:repair}). Feed $x$ on $U$
to the first, putting zero on every other input. Carry its $W$
outputs to a new hub on $h$ private paths of length $L$.
The hub computes $-C_0^{-1}T[W,U]x$ locally and sends the coordinates
to the $V$ inputs of the second copy on another $h$ private paths
of length $L$. Set all other inputs of the second copy to zero.
Identify the two copies of each output location for $U$, maintaining
their states separately. Local addition yields exactly $Sx$ by
\eqref{eq:schur}. Set inputs of discarded diagonal positions to zero,
and divide each retained output by its nonzero diagonal entry.
If $h=0$ no hub or second execution is needed.

All communications are ordered from the first copy through the hub
to the second copy. The additional cost is $2hL$. A simple path
through the hub traverses at least one complete private path. A path
avoiding the hub can ignore the dangling segments of the private
paths; projecting both copies onto the original graph gives a walk
of no greater length with the original endpoints. This projection
is well defined even when distinct coordinates share a location:
only copies of the same location are identified. The distance bound
therefore survives the correction.
\end{proof}

For $L$ of logarithmic order it now suffices to realize $P=O(R)$
and $h_0=O(R/L)$. The latter condition is much stronger than a
small fixed relative error rank, but weaker than exact recovery.
The next sections construct a transfer at precisely this scale.
\FloatBarrier

\section{Two orders of interpolation on a high-girth graph}\label{sec:graph}

The graph in this section is an indexing device, not yet the physical
network. Its edges index symbols, and the symbols incident to a vertex
form a local evaluation code. We call such an incidence set a \emph{star}.
Each edge in one block specifies an input at its left end and a
desired output at its right end, not a communication link.

\subsection{The incidence graph}

Fix $Q=64$, set $D=Q^2=2a$, $b=Q/2$, and write $F=\field_D$.
For any integer $s\ge2$ choose $K=\field_{D^s}$ and $t$ with $F(t)=K$.
Put
\[
 G_0=\SL_2(K),\quad N=|G_0|=D^s(D^{2s}-1),\quad
 n=a^2N,\qquad d=DQN,\qquad h_2=d/2=2n/Q .
\]
Here $n$ counts positions in a block, not final sessions; $h_2$ is the
target rank for correction and $d$ counts coefficients in the inner
solve. To count the group, the first column of a determinant-one matrix is any nonzero
vector, and the second lies in an affine line of size $D^s$.
In particular $\log n=3s\log D+O_Q(1)$. Scalars for communication
belong to $F$; $K$ indexes the graph and supplies finite-dimensional
$F$-spaces for local computations.

Write $T_x=I+xE_{12}$ and $V_y=I+yE_{21}$ for the two elementary
shears. The left vertices are $(p,g)\in F\times G_0$ and the right
vertices are $(x,u)\in F\times G_0$. Declare them adjacent if
\begin{equation}\label{eq:graph}
 u=V_{tp}T_xg .
\end{equation}
At fixed $p,g$ there is exactly one edge per $x$, and at fixed $x,u$
exactly one per $p$. Hence this is a simple $D$-regular bipartite graph.
In characteristic two both shears are involutions. The coordinate
$w_e=T_xg=V_{tp}u$ therefore labels an edge together with $(p,x)$.
Moving along a left star from $x$ to $x'$ multiplies $w_e$ on the left
by $T_{x+x'}$; moving along a right star from $p$ to $p'$ multiplies
it by $V_{t(p+p')}$.

\begin{lemma}\label{lem:girth}
Every cycle of the incidence graph has length at least $4s$.
\end{lemma}
\begin{proof}
A simple cycle of length $2\ell$ gives a product of $\ell$ alternating
pairs of shears with nonzero difference labels. Start at an edge of
the cycle and order the factors so that the product maps its coordinate
$w_e$ back to itself. Replacing $t$ by an indeterminate $z$ gives a
matrix $P(z)$ over $F[z]$ with determinant one. Since $w_e$ is
invertible, $P(t)=I$. The degree of $\operatorname{tr}P(z)$ is exactly
$\ell$: to get degree $\ell$ one must take $zyE_{21}$ from each lower
shear. Cyclic invariance of trace and
$E_{21}T_x E_{21}=xE_{21}$, $\operatorname{tr}(E_{21}T_x)=x$
give the product of all the nonzero difference labels as the leading
coefficient. On the other hand every entry of $P-I$ is divisible by
the degree-$s$ minimal polynomial of $t$. Its square divides
$\det(P-I)=\operatorname{tr}P$ in characteristic two. Hence
$\ell\ge2s$.
\end{proof}

\subsection{The missing block}

Choose additive hyperplanes $A_0,B_0\subset F$ over $\field_2$
and denote their other cosets by $A_1,B_1$, respectively. Partition
the edges into $E_{ij}$ according as $p\in A_i,\ x\in B_j$.
Each block contains $n$ edges. On a left star require the values to
be evaluations of a polynomial in $x$ of degree less than $a$. On a
right star impose the same degree bound in $p^Q$. The latter labels
are distinct since the $Q$-power map is a field automorphism. Write
$\mathcal C$ for the space of edge assignments satisfying every star.

Any $a$ evaluations on a star uniquely specify its polynomial. Thus
each arrow in Figure~\ref{fig:blocks} is an invertible linear map.
Let $F_+$ denote the map from $E_{00}$ to $E_{11}$ via $E_{01}$,
and $F_-$ the one via $E_{10}$. Set
\[
 M=F_-^{-1}F_+,\qquad \Delta=F_--F_+,\qquad A=I-M=F_-^{-1}\Delta .
\]
The uncorrected computation applies $F_+$ and returns by $F_-^{-1}$.
Its transfer is $M$ and its error has the same rank as $\Delta$.

\begin{figure}[ht]
\centering
\begin{tikzpicture}[>=Stealth,font=\small]
\node[draw=jade,thick,rounded corners=2pt,inner sep=5pt] (a) at (0,0) {$E_{00}$};
\node (b) at (3.4,0) {$E_{01}$};
\node (c) at (0,-1.7) {$E_{10}$};
\node[draw=navy,rounded corners=2pt,inner sep=5pt] (d) at (3.4,-1.7) {$E_{11}$};
\draw[->,thick,jade] (a)--node[above] {left} (b);
\draw[->,thick,jade] (b)--node[right] {right} (d);
\draw[->,thick,navy] (a)--node[left] {right} (c);
\draw[->,thick,navy] (c)--node[below] {left} (d);
\node[align=left,anchor=west,text width=6.2cm] at (5.25,-.85)
{Each arrow changes half of a star.\\[3pt]
The two answers agree precisely on the restrictions of global codewords.};
\end{tikzpicture}
\caption{\textbf{The discrepancy is a matrix on one block.}
The upper route computes $F_+$ and the lower route computes $F_-$;
their discrepancy is $\Delta=F_--F_+$.
Arrows describe interpolation, not physical links.}
\label{fig:blocks}
\end{figure}

\begin{lemma}\label{lem:kernel}
Restriction to $E_{00}$ identifies $\mathcal C$ with $\ker\Delta$.
Consequently $r_0:=\rk\Delta=n-\dim_F\mathcal C$.
\end{lemma}
\begin{proof}
The $E_{00}$ values determine both adjacent blocks by interpolation,
so a consistent completion is unique. The remaining right stars
prescribe $F_+$ on the last block and the remaining left stars
prescribe $F_-$. Their agreement is necessary and sufficient.
\end{proof}

\section{The rank bound and the size of the correction}\label{sec:rank}

We need more than a code of positive rate. The implementation in
Section~\ref{sec:solver} can correct a block of size $h_2$ per scalar
layer, up to a residual of order $n/s$. If the discrepancy had rank
$h_2+\delta n$ for any fixed $\delta>0$, subtracting a matrix of
rank at most $h_2$ would still leave at least $\delta n$ independent
directions. The following estimate matches the leading term.

\begin{theorem}[Geometric estimate]\label{thm:rank}
For $Q=64$ and $s\ge2$ with the parameters of Section~\ref{sec:graph},
\begin{equation}\label{eq:rank-target}
 \dim_F\mathcal C\ \ge\ a(a-Q)N-\frac{QN}{3(D-1)}D^{1-s},
 \qquad
 r_0\ \le\ h_2+\frac{QN}{3(D-1)}D^{1-s}.
\end{equation}
\end{theorem}

By Lemma~\ref{lem:kernel} the two inequalities are equivalent since
$aQN=h_2$. The remainder is $O_Q(N^{2/3})=o_Q(n/s)$ because
$N=D^s(D^{2s}-1)$. The protocol uses only the one-sided estimate
$r_0\le h_2+O_Q(n/s)$. In particular the stronger remainder in
\eqref{eq:rank-target} is not a requirement on the solver.

\paragraph{How the estimate is obtained.}
The full proof occupies Appendix~\ref{app:geometry}. The key is to
count simultaneous polynomial assignments rather than estimate the
individual ranks of two interpolation matrices. Set $X=x^a$ and
$P=p^b$, so that $X^2=x$ and $P^2=p^Q$ for the labels in $F$.
Squaring all entries of a codeword for the variables $X,P$ gives a
semilinear bijection to the original code. Extending the coefficient
field to an algebraic closure does not change matrix ranks.

Draw the grid of horizontal and vertical lines with labels in $F$
in the $(X,P)$-plane. On a covering surface each line lifts to $N$
curves, one per star. Their intersections are precisely the edges
of \eqref{eq:graph}. A section of a suitable line bundle gives a
polynomial of degree at most $a-1$ on each curve. At an intersection
the two polynomials agree because they are restrictions of the
same section. Evaluation is injective, so counting sections gives
a lower bound on code dimension.

How many independent sections does this give? Riemann--Roch
gives a lower bound of $a(a-Q)N$ plus the Euler characteristic of
an auxiliary bundle. Frobenius gives three choices whose Euler
characteristics sum to a nonnegative number, but two need
adjustments to get the degrees right on the grid. The first
adjustment at infinity costs order $N$, too much for the solver.
Corrections along exceptional curves bring the loss down to order
$ND^{1-s}$, so one of the adjusted Euler characteristics is at least
$-QN D^{1-s}/(3(D-1))$. Lemma~\ref{lem:critical-field} identifies
the local fields at infinity needed to compute these corrections.
The geometry serves only to bound the rank. It introduces no nonlinear
operations into the communication protocol.

\section{Reducing the rank of the defect inside a packet}
\label{sec:solver}

Theorem~\ref{thm:rank} allows a leading term $h_2=2n/Q$ per
scalar layer. Sending this fixed fraction along long paths would
cost too much. We reduce the residual rank to $O_Q(n/s)$ per layer
at linear cost by processing many layers together. At each level,
four input components require only two recursive calls per pair
of power indices. This halves the inherited rank bound per scalar. We use $j_*$ levels
with packet widths $w_j$:
\[
 j_*=\lceil\log_2 s\rceil,\qquad
 w_j=(4s^2)^j,\qquad w=w_{j_*},\qquad B=4s^2w.
\]
At each of the $n$ positions use a packet of $B$ scalars over $F$.
Write $\bar L=L\otimes I_B$ for any position operator $L$.
All ranks and communication costs in this section are over $F$.
An approximate right inverse of a square matrix $P$ is a linear map
$S$ for which we bound $\operatorname{rank}(I-PS)$; we do not require
$P$ to be invertible. This is a deterministic rank bound, not a
probability of error.

\begin{proposition}[Packet solver]\label{prop:solver}
With $d=DQN$ and $h_2=d/2$, there are a readout
$\mathcal R:F^{nB}\to F^{h_2B}$, an injection map
$\mathcal V:F^{h_2B}\to F^{nB}$, and a linear solver $\mathcal B$ on
$F^{h_2B}$ such that
\begin{equation}\label{eq:sol-2}
 \mathsf C=\mathcal R\bar\Delta\mathcal V,\qquad
 \mathsf C\in F^{h_2 B\times h_2 B},\qquad
 e:=\operatorname{rank}(I-\mathsf C\mathcal B)\le 13dsw .
\end{equation}
The correction satisfies
\begin{equation}\label{eq:sol-3}
 \begin{aligned}
 r_0-h_2
 &\le \frac{1}{B}\operatorname{rank}
  \bigl(\bar\Delta-\bar\Delta\mathcal V\mathcal B
                        \mathcal R\bar\Delta\bigr)\\
 &\le r_0-h_2+\frac{13d}{4s}=O_Q(n/s).
 \end{aligned}
\end{equation}
The maps admit a fixed sequence of $O_Q(nB)$ intersite scalar
transmissions. Reusing the $O_Q(n)$ sites at each recursion depth
with free local storage gives $O_Q(n(1+\log s))$ intermediate sites
in all, with adjacency degree bounded solely in terms of $Q$.
Each readout and each injection has an interface at right stars:
$bDN$ groups of width $B/2$ in total, plus $D-Q$ groups of width $B/4$
at each of $2QN$ selected right stars. Outside this interface the readout uses
only the $A_1$ half of the $p$-labels and the injection uses only the
$A_0$ half. Both may use all $x$-labels.
\end{proposition}

Here \emph{injection} refers to the direction of data movement, not an
assertion of injectivity. The degree bound counts distinct neighbors.
Repeated transmissions, including those in the reverse direction, all
count towards the cost.

\paragraph{Why compress to precisely this size?}
For two square matrices $P,S$ of the same order, $P$ and $S$ give
mutually inverse maps between the fixed spaces of $SP$ and $PS$.
Consequently
\begin{equation}\label{eq:sol-sides}
 \operatorname{rank}(I-PS)=\operatorname{rank}(I-SP).
\end{equation}
The fixed-space argument also works for maps between spaces of
different dimensions. In fact, it gives an exact identity here. Put
$W=\operatorname{im}\bar\Delta$, $U=F^{h_2B}$ and let
$P=\mathcal R|_W:W\to U$ and $S=\bar\Delta\mathcal V\mathcal B:U\to W$.
Then $PS=\mathsf C\mathcal B$. The map $P$ sends any fixed vector
of $SP$ to a fixed vector of $PS$, and $S$ sends it back. The
same argument with the roles reversed proves bijectivity. Both
fixed spaces thus have dimension $h_2B-e$. Since $\bar\Delta$
surjects onto $W$, rank--nullity on $W$ gives
\begin{equation}\label{eq:rank-identity}
 \operatorname{rank}\bigl((I_W-SP)\bar\Delta\bigr)
  =\dim W-\dim\ker(I_W-SP)=(r_0-h_2)B+e .
\end{equation}
This gives both inequalities in \eqref{eq:sol-3}. Now use Theorem~\ref{thm:rank} and
$N^{2/3}=O(N/s)$. In particular, compressing to a fixed fraction less
than $h_2 B$ would leave a linear deficit in this argument.

\subsection{Two changes of basis isolate the leading term}

Use independent copies $K_1,K_2$ of $K$ with chosen copies $t_1,t_2$
of $t$. The packet space is
\[
 K_1^2\otimes_F K_2^2\otimes_F F^w .
\]
Multiplications on different factors commute. No field structure on the
tensor product is needed. The key observation is that a group
permutation can act on the packet at no extra communication cost.
If $L_z$ sends position $v$ to $zv$, changing basis at position $v$ by
a representation $\rho(v)$ conjugates $L_z\otimes I$ to
$L_z\otimes\rho(z)$, since $\rho(zv)=\rho(z)\rho(v)$.
The permutation of positions remains fixed throughout.

Along a left star the group coordinate changes by an upper shear;
along a right star it changes by a lower shear. Thus the two
interpolation paths in $\Delta$ apply the shears in opposite orders.
Raise matrix entries to the power $a$ on $K_1^2$ and set $\tau=t_1^a$.
The outer power index labels coefficients in the power basis of
$\tau$. After elimination the coefficient of $\tau$ at each right
star is a scaled Vandermonde product of rank $b$. Complete its $b$
pivot rows and columns with left and right null directions.
The result, derived in Appendix~\ref{app:solver}, is
\begin{equation}\label{eq:sol-6}
 \begin{pmatrix}\tau J+E&F_1\\G_1&H\end{pmatrix},\qquad
 J\text{ invertible of order }bDN .
\end{equation}
The constant term in \eqref{eq:sol-4} contains no multiplication by
$\tau$. The subsequent row and column operations, including pivot
selection, use the same matrices over $F$ at each outer power index.
Thus each of $E,F_1,G_1,H$ has an identity factor on that index.
There are $bDN=h_2$ pivots, but each carries just $2sw$ scalars
at each of $s$ powers, hence $2s^2w=B/2$ scalars in all.
The null directions must supply the other half of the block.

On $H$ use the entrywise $b$th-power representation on $K_2^2$,
conjugated by $\operatorname{diag}(1,t_2^{-b})$, and put $\nu=t_2^b$.
The result is affine in multiplication by $\nu$. To describe its
linear coefficient, write $X_x=x^a$ and $P_y=y^b$.
At each left star let $U$ evaluate polynomials of degree $<Q$ in $X_x$,
and at each right star let $S$ evaluate polynomials of degree $<D-Q$
in $P_y$. Index both outputs by the same edges of the full graph.
Let $J_Q$ reverse the $Q$ coefficients at each left star. The coefficient
of $\nu$, after a column permutation, is
\begin{equation}\label{eq:sol-7}
 T J_Q T^\top,\qquad T=S^\top U .
\end{equation}
There are $d$ columns in $T$. To compress this coefficient we need
a left inverse of $T$, but only up to low rank and using few right stars.
These two requirements are what the recursion below achieves.

\begin{lemma}[Restricted readout]\label{lem:sol-readout}
There is a map $B_T$ using only the rows of $T\otimes I_w$ at $2Q$
fixed $x$-labels, over all group elements, such that
\begin{equation}\label{eq:sol-8}
 \operatorname{rank}\bigl(I-B_T(T\otimes I_w)\bigr)\le 5dw/s.
\end{equation}
Both $B_T$ and $B_T^\top$ cost $O_Q(nw)$ scalar transmissions on
adjacency graphs of degree $O_Q(1)$.
\end{lemma}

We use the rank estimates as $s\to\infty$. The bound $13dsw$ on $e$
in \eqref{eq:sol-2} improves on the dimension bound $h_2B=2ds^2w$
for $s\ge 7$, and $5dw/s$ in \eqref{eq:sol-8} improves on $dw$
for $s\ge 6$.

\subsection{Four components and two recursive calls}

\begin{proof}[Proof of Lemma~\ref{lem:sol-readout}]
At a right star, $\ker S^\top$ is exactly the space of evaluations of
polynomials of degree $<Q$ in $P_y$: the exponent in each inner product
is at most $D-2$, so the sum over $F$ vanishes, and the dimensions
agree. Choose a linear section of $S^\top$ at each selected star.
Applied to data $Tz$, it returns a representative of $Uz$ up to an
unknown right polynomial of degree $<Q$.

Select $2Q$ of the available $x$-labels whose images $X_x$ form
an additive subspace; partition the $P_p$-axis into $Q/2$ additive cosets of size
$2Q$ of a fixed subspace. Restrict to one such rectangle, keeping all
group positions. Write $U_X,U_P$ for the left and right evaluation
matrices of degree $<Q$ on this rectangle, in common edge order.
The left coefficients and the unknown right polynomial together
produce the representative through the square map
\[
 \Psi=[\,U_X\ \ U_P\,],\qquad n_0=(2Q)^2N .
\]
Each side contributes $Q$ columns per star and hence
$n_0/2$ columns in total. A true coefficient vector depends linearly on $z$.
Even without uniqueness, \eqref{eq:sol-sides} bounds the rank of the
coefficient error by that of the right-inverse residual.

At recursion depth $j$ let $E_j$ bound the residual rank and $C_j$ the
transmission count, both divided by packet width $w_j$. The zero map
gives $E_0=n_0$, $C_0=0$. Each new level uses two independent
copies of $K^2$ and an inner packet of width $w'=w_{j-1}$.
Their tensor product gives four components; each has $s^2$ coordinates
per inner scalar, indexed by one basis power from each copy.
In characteristic two, the even and odd
parts of an interpolant separate its value into a low-degree evaluation
and the label times another low-degree evaluation. This allows three of
the four component equations to be solved exactly. The last equation
involves multiplication by the two field generators. Each acts as
a shift of one power index except at its last column.
Appendix~\ref{app:solver} derives the elimination.

Replacing the shifts by cyclic ones and breaking one dependency costs
at most $3s n_0w'$ in rank. The remaining system can be solved along
$s$ diagonals. On each diagonal its leading block factors into $s$
copies of a coefficientwise field conjugate of $\Psi$, a permutation,
and the transpose of the first factor. Hence each diagonal uses $s$
forward and $s$ transposed subcalls. The errors add in rank, because
the residual on a diagonal lies in a fixed error space even when its
right-hand side depends on the earlier approximate solutions. Dividing
by $w_j=4s^2w'$ gives
\begin{equation}\label{eq:sol-rec}
 E_j\le\frac{3n_0}{4s}+\frac12 E_{j-1},\qquad
 C_j\le c_Q n_0+\frac12 C_{j-1}.
\end{equation}
Thus the recursive cost contracts for the same reason as the rank:
the four input components require only two subcalls per power-index
pair. At $j=j_*$ we have
\[
 E_{j_*}\le\frac{3n_0}{2s}+2^{-j_*}n_0
 \le\frac{5n_0}{2s},\qquad C_{j_*}\le 2c_Q n_0 .
\]
By \eqref{eq:sol-sides}, the same rank bound applies to recovery on
consistent inputs. Composing with the linear maps from $z$ to the true
coefficient vectors and retaining the left coefficients cannot increase
it. Each left star occurs in exactly one rectangle. Summing over the
$Q/2$ rectangles gives $(Q/2)(5n_0/(2s))=5d/s$ per scalar layer,
hence \eqref{eq:sol-8} for width $w$.
The sections and all uses of the selected data may be computed on the
solver side of the interface. The communication and degree assertions,
including transposition, are detailed in Appendix~\ref{app:solver}.
\end{proof}

\subsection{Combining the two blocks}

\begin{proof}[Completion of the proof of Proposition~\ref{prop:solver}]
In the lower block apply $B_T$ on the left and $B_T^\top$ on the right,
independently at each middle power index. Writing
$P_*=B_T(T\otimes I_w)$, the middle leading coefficient becomes
\[
 P_*(J_Q\otimes I_w)P_*^\top.
\]
It differs from $J_Q\otimes I_w$ by rank at most $10dw/s$, by
\eqref{eq:sol-8} applied on each side. The reversal is its own inverse,
so it is an approximate right inverse with that same error bound.

For a degree-$s$ generator $\eta$ over $F$, multiplication by
$\eta^{-1}$ in its own power basis differs from the truncated backward
shift in just one column. In a system $H_1+\eta^{-1}H_0$ of block size
$u$ per power, this substitution costs at most $u$ in rank. Back
substitution in decreasing power order with an approximate right inverse
of $H_1$ of residual rank $e_1$ then gives residual rank at most
$se_1+u$ for the true system. Indeed each truncated equation has its
residual in the same fixed $e_1$-dimensional space in its own output
block, and the omitted column contributes at most $u$ more dimensions.

Write the compressed lower block as $D_0+\nu D_1$, where $D_1$ is the
coefficient displayed above. Multiply the lower equations by $\nu^{-1}$
and apply this argument in the power basis of $\nu$, with $u=dw$.
The resulting solver $\mathcal S_{\rm mid}$ for the original lower
block has residual rank at most $s(10dw/s)+dw=11dw$.

For each outer power the two blocks now both have size $dsw$
(the upper size is $2bDNsw$). Multiply only the upper row of
\eqref{eq:sol-6}, after compression, by $\tau^{-1}$. Write
$\widetilde J=J\otimes I_{2sw}$ and let $\widetilde G_1$ be the
transformed lower left block. For a right-hand side $(c_1,c_2)$,
put $z=c_2-\widetilde G_1\widetilde J^{-1}c_1$. The leading matrix
and its approximate right inverse are
\[
 H_1=\begin{pmatrix}
        \widetilde J&0\\
        \widetilde G_1&D_0+\nu D_1
      \end{pmatrix},
 \qquad
 S_1\begin{pmatrix}c_1\\c_2\end{pmatrix}
   =\begin{pmatrix}\widetilde J^{-1}c_1\\ \mathcal S_{\rm mid}z\end{pmatrix}.
\]
Taking the residual to be the right-hand side minus the computed
left-hand side gives
\[
 (I-H_1S_1)\begin{pmatrix}c_1\\c_2\end{pmatrix}
   =\begin{pmatrix}
       0\\ \bigl(I-(D_0+\nu D_1)\mathcal S_{\rm mid}\bigr)z
     \end{pmatrix}.
\]
The upper residual vanishes and the lower one belongs to the
residual space of the middle solver. Thus
$\operatorname{rank}(I-H_1S_1)\le11dw$. Back substitution
moves the remaining upper-row terms to the right-hand side using
the already computed higher powers. In the power basis of $\tau$,
$u=2dsw$ gives a total of at most
\[
 s(11dw)+2dsw=13dsw .
\]
Both powers are generators because they are Frobenius conjugates in
their respective copies. These shifts are used only for the solves,
not in the transformations defining the compressed matrix.

The row transformations and compression define $\mathcal R$; their
column counterparts define $\mathcal V$. The two back substitutions,
including the exact row scalings, define $\mathcal B$. The order of
$\mathsf C$ is $2ds^2w=h_2B$, proving \eqref{eq:sol-2}.
The upper coordinates retain $B/2$ scalars per pivot. The lower
coordinates, before $B_T$, have $D-Q$ groups per selected right star,
each carrying the two independent power indices and the inner packet,
hence $s^2w=B/4$ scalars. Appendix~\ref{app:solver} gives the layout and
accounts for all transmissions. The fixed-space argument above now
gives \eqref{eq:sol-3}.
\end{proof}

\section{Keeping the pairs far apart}\label{sec:wiring}

The solver reduces the rank of the error, but its connections could
also reduce the distances between sources and sinks. In particular,
computing a correction at a single hub adjacent to all the terminals
would leave a two-hop route for every pair. We will separate the
connections that could create shortcuts from the rest of the computation.
There are fewer of these connections than there are packets to deliver.
This strict inequality makes it possible to implement the connections
by smaller groups of copies of the same network.

Throughout this section, distance refers to the undirected graph of
physical adjacencies: repeated transmissions between two locations count
as one adjacency for distance, but each transmitted field element counts
separately towards cost. Call one copy of the interpolation circuit with its solver
a module. Each module has $n$ packets of $B$ field elements.
We start with $n^4$ modules so that, even at the last recursive
level, a newly exposed random connection on a short walk
is unlikely to lead to a previously visited module.

\begin{proposition}[Long pairs with a low-rank error]\label{prop:long}
For all sufficiently large $s$, there is a fixed, strictly causal
linear computation over $F$ with $R$ scalar input--output pairs and
transfer matrix $T$ such that
\[
 R=(1-o(1))n^5B,\qquad
 T=I_R+H,\qquad
 \operatorname{rank} H=O_Q(R/s).
\]
The computation uses $O_Q(R)$ scalar transmissions, and the endpoints
of each pair are at distance at least
$L=\lfloor c\log n\rfloor=\Theta_Q(s)$ for a constant $c>0$.
The $B$ scalar pairs in a packet may share their physical endpoints.
\end{proposition}

\subsection{A module with two rounds of external communication}

Take one input packet and one output packet per edge of $E_{00}$,
at its left and right ends, respectively. Call such a pair a
\emph{slot}. An edge indexing a slot is not supplied as a communication
link. A \emph{mark} is a request to transport one packet between two
specified ports. Initially we analyze a module as if every request
were fulfilled exactly; its \emph{unmarked graph} contains the ports
but none of these links.

The main branch computes $\bar M x_0$ on the vector $x_0$ of $n$
input packets. It reads $\bar F_+x_0$ halfway through the computation.
A separate branch computes $\bar F_-x_0$ on the same input.
Apply the readout $\mathcal R$ of Proposition~\ref{prop:solver} to
these two vectors separately. The first round of marks carries the
intermediate data of the two readouts into a private central network.
There the readouts are completed, subtracted, and passed to
$\mathcal B$, giving
\[
 y=\mathcal B\mathcal R\bar\Delta x_0 .
\]
The second round of marks serves two separate copies of the injection
$\mathcal V$. One delivers $\mathcal V y$ to the main output locations;
the other delivers it to the inputs of a fresh copy of $\bar M$.
Subtracting the output of this copy gives the module transfer
\[
 U_{\mathrm{mod}}
   =\bar M+(I-\bar M)\mathcal V\mathcal B\mathcal R\bar\Delta .
\]
The rank estimate now applies to the actual input and output slots:
\[
 \bar F_-(I-U_{\mathrm{mod}})
   =\bar\Delta-\bar\Delta\mathcal V\mathcal B\mathcal R\bar\Delta ,
 \qquad
 \operatorname{rank}(I-U_{\mathrm{mod}})=O_Q(nB/s),
\]
by invertibility of $\bar F_-$ and \eqref{eq:sol-3}.

\begin{lemma}[Module interface]\label{lem:module-interface}
Each round uses at most $5n/16$ marks. Apart from the marks the module
uses $O_Q(nB)$ scalar transmissions and has degree bounded in terms of
$Q$ alone. In its unmarked graph:
\begin{enumerate}
\item the two ports of each mark are disconnected;
\item the two ends of each slot are at distance at least $4s-1$.
\end{enumerate}
\end{lemma}

The key to the count is to cut the lower block at the selected right
stars, \emph{before} mixing data from different stars. Each of the four
interfaces needs at most $bDN+2QDN$ whole packets, including padding.
The key to distance is to keep the two readouts separate until their
data reach the central network, and to keep the two injections separate
after they leave it. Appendix~\ref{app:wiring} proves the lemma by
projecting walks to the base graph and counting signed crossings of
$E_{00}$. In particular, even paths that go backwards through a
computation are subject to the distance bound.

\subsection{Replacing marks by calls to smaller groups}

\begin{figure}[ht]
\centering
\includegraphics[width=.94\linewidth]{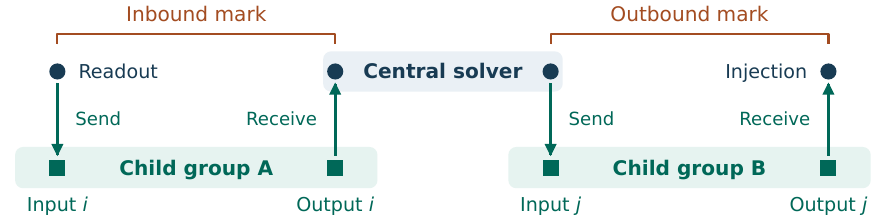}
\caption{\textbf{A mark requests communication without providing an edge.}
At nonterminal levels each bracketed request uses two physical links to opposite ends of
one child slot. Circles and squares denote distinct parent and child
ports. Arrows specify the transmission schedule, not directed capacities.
The two rounds use disjoint child groups and independent assignments.}
\label{fig:wiring}
\end{figure}

Start with $J_0=n^4$ disjoint modules in one root group. The power
four is a convenient choice: it leaves a polynomially large pool of
modules even at the last recursive level, while adding only a constant
factor to the logarithm of the number of sessions. We make no claim
of optimality for this exponent. For each
group of $J_\ell$ modules allocate two disjoint child groups, one per
round of marks, each of size
\[
 J_{\ell+1}=\lceil 3J_\ell/8\rceil .
\]
Assign the marks of each round injectively to slots of its child group.
There is room since $(5n/16)J_\ell\le nJ_{\ell+1}$. Each assignment
adds two physical links: from the sending port to the child input,
and from the corresponding child output to the receiving port. No
vertices are identified (Figure~\ref{fig:wiring}). Set unused
inputs to zero and ignore their outputs. At the last level, replace
each mark by a private path of length $L$ instead of making another
call. The last level has index
\[
 \ell_*=\left\lceil\frac{\log\log n}{\log(4/3)}\right\rceil .
\]

The group runs both readout branches of all its modules, calls the
first child group once, runs the central computations, calls the
second child group once, and finishes the two injections and the output
computations. Each call waits for all its inputs and finishes before
its outputs are used. Serializing transmissions in this order gives
a fixed strictly causal schedule. We do not assume that a child
returns exactly what it was sent.

\begin{proof}[Proof of Proposition~\ref{prop:long}]
Implement every module with the split sites of
Lemma~\ref{lem:port-degree} before choosing any assignments.
This is the physical layout of the computation in the proposition.
We measure its cost and distances on this layout and keep it for
the exact correction in Section~\ref{sec:assembly}. No distance
lower bound on the unsplit layout is inferred from splitting.

There are $2^\ell J_\ell=J_0(3/4)^\ell+O(2^\ell)$ modules at depth
$\ell$, since the per-group rounding errors sum to at most
$\sum_{j\ge0}(3/8)^j$. Thus the total number of modules is $O(J_0)$,
and the last level has $O(J_0/\log n)$ modules. The latter bound pays
for the private paths: $B$ scalar transmissions per hop, $L=O(\log n)$
hops per path, and at most $n$ paths per last-level module. All other
connections and computations together also cost $O_Q(nJ_0B)$.

To bound the error, replace group transfers by identities in order
from the leaves to the root, solely for the analysis. When a group
is reached its children already act as identities. Its transfer is
therefore a direct sum of $J_\ell$ copies of $U_{\mathrm{mod}}$.
Fix every other group and write $X$ for the transfer of the one
being replaced. Its parent forms the input to this call before
seeing its output, and calls it only once. The parent transfer
therefore has the form $H_{\rm skip}+H_{\rm out}XH_{\rm in}$ with fixed linear maps:
$H_{\rm in}$ produces the input, $H_{\rm out}$ propagates the output and $H_{\rm skip}$
accounts for data bypassing the call. Padding and projection are
included in these maps. Composing up the ancestor chain preserves
this affine form. Hence the root transfer changes by a matrix
$P(X-I)Q'$ of rank at most $J_\ell\operatorname{rank}(I-U_{\rm mod})$.
Telescoping over all replacements, including the root, bounds the
total rank of the discrepancy by
\[
 \sum_{\ell=0}^{\ell_*}2^\ell J_\ell
 \operatorname{rank}(I-U_{\rm mod})=O_Q(nJ_0B/s).
\]

It remains to choose the assignments. Choose them independently and
uniformly within each round of each group. A short simple path between
the ends of a root slot must encounter a cycle in the multigraph of
module assignments: a tree would force a return through the two ends
of a slot or the two ports of a mark in a single unmarked module.
Lemma~\ref{lem:module-interface} precludes both for $L<4s-1$.
The exposure argument in Appendix~\ref{app:wiring} bounds the
probability of a short path for any specified root slot by
\[
 O\!\left((\Delta_Q+1)^L L^2/J_{\ell_*}\right)=o(1),
\]
where $\Delta_Q$ bounds the degree after the links are added.
Lemma~\ref{lem:port-degree} permits $\Delta_Q=3$ and the choice
$c=1/\log(2D)$. Hence some fixed layout has only $o(nJ_0)$
bad root slots. The randomness is in selecting the graph, not in
transmitting messages.

Distances were tested in the full graph, including paths through
bad slots. Keep every link, set bad inputs to zero and ignore
their outputs. Restriction to the corresponding
principal submatrix cannot increase the error rank. The remaining
$R=(1-o(1))nJ_0B$ scalar pairs have the asserted cost, distance and
rank bounds.
\end{proof}

\section{From one batch to the tight gap}\label{sec:assembly}
\begin{proof}[Proof of Theorem~\ref{thm:main}]
Apply Lemma~\ref{lem:repair} to Proposition~\ref{prop:long}. There are
$R=(1-o(1))n^5B$ scalar pairs, the error has rank $O_Q(R/s)$, and
$L=\Theta_Q(s)$. The private paths therefore cost $O_Q(R)$ transmissions.
We obtain an exact linear computation for
\[
 k_s=R-O_Q(R/s)=(1-o(1))n^5B
\]
pairs at distance at least $L$, using $O_Q(k_s)$ transmissions.

\paragraph{One channel per event.}
Attach a new source leaf and a new sink leaf to the appropriate
locations for every retained scalar pair, even when coordinates
shared endpoints in the packet computation. Read each source once
and write each sink once. Keep these terminal edges intact.
For each of the $P'$ intersite transmissions of the corrected batch,
allocate a private two-edge path through a fresh relay, even if the
same two locations have already communicated in either direction.
The resulting graph has $2P'+2k_s$ edges before bridging. It is
simple: each new relay has two distinct neighbors and is used in
only one path. Projecting each two-hop passage back to the original
adjacency shows that the designated distances cannot decrease.
All relays forward in a later round.

Each input and its corresponding output are in the same component:
changing an input cannot affect a different component, whereas the
transfer is exact. Drop components with no sessions. Connect the
others in a tree by bridges between nonterminals. A simple path
between two vertices of an old component cannot use a bridge, so
distances do not decrease. There are at most $k_s-1$ bridges. The
resulting graph $G_s$ is connected, has $O_Q(k_s)$ edges, and
satisfies the terminal requirements.

\paragraph{Coding rate.}
Serialize the finite list of events, including the two hops of every
subdivided transmission, in a causal order of length $T_0$. Each
physical edge is used at most once in this list. Start a fresh batch
in every round, storing all batch states separately. If edge $e$ is
used at offset $i_e$ in a batch, its uses in distinct batches are at
distinct times $j+i_e$. The direction is predetermined, and every
dependency is on an earlier time within its batch. The common rate for
$m$ batches is $m/(m+T_0-1)$, which tends to one with the graph fixed.
A cut around any one terminal gives the converse even for arbitrary
local functions. Thus $\linearcap(G_s;F)=\codecap(G_s)=1$, where we
suppress the list of pairs.

\paragraph{Routing rate.}
In contrast, every unit of routed flow for a session consumes at
least $L$ units of aggregate edge capacity. For any feasible path
weights with common rate $\lambda$,
\[
 k_sL\lambda\le
 \sum_{i,P}|P|f_{i,P}
 =\sum_{e\in E(G_s)}\sum_{i,P:\ e\in P} f_{i,P}
 \le |E(G_s)|.
\]
Here $|P|$ is the number of edges of $P$. Hence $\flow(G_s)=O_Q(1/s)$.

\paragraph{All sufficiently large session counts.}
The packet width $B=4s^2(4s^2)^{\lceil\log_2 s\rceil}$ satisfies
$\log B=O((\log s)^2)$. Consequently
\[
 \log k_s=15s\log D+O_Q((\log s)^2),\qquad
 \frac{\log k_{s+1}}{\log k_s}\longrightarrow1.
\]
For any sufficiently large integer $k$ choose the largest $s$ with
$k_s\le k$. This exists since $k_s\to\infty$ and tends to infinity
with $k$. We have $\log k_s\le\log k<\log k_{s+1}$, so
$\log k_s\sim\log k$; no bounded ratio of the counts themselves is
needed. For each of the $k-k_s$ additional pairs use two fresh leaves
at a new center and join the center by a bridge to a nonterminal in
$G_s$. These pairs can be served independently at capacity one.
For any common fractional rate on the enlarged graph, restriction to
the old pairs is feasible in $G_s$ because no old simple path can
enter a new branch. Thus the enlarged graph has $\flow=O(1/\log k)$
and coding capacity one as claimed. To see the dependence on the
communication budget, let $C_E$ be any uniform constant such that
$|E(G_s)|\le C_E k_s$ for large $s$. Then $\log k/L\to 5/c$,
since $\log n=3s\log D+O_Q(1)$. Thus $A=6C_E/c$ suffices after
increasing $k_0$. We have not optimized $C_E$.
\end{proof}

\section{Conclusion}\label{sec:conclusion}

The counterexamples to the Li--Li conjecture showed that network
coding can outperform fractional routing in undirected networks.
Corollary~\ref{cor:tight} determines how large the advantage can be:
for $k$ unicast pairs, the worst-case ratio grows as $\Theta(\log k)$.
Linear codes over the fixed field $\field_{4096}$ suffice to attain
this order, even though the upper bound allows arbitrary coding
functions.

On the networks of Theorem~\ref{thm:main}, the cut bound and the
zero-error linear coding capacity are both one. The entire
flow--cut gap therefore appears as a coding advantage.

The key distinction is how often one must pay for distance.
Routing one unit for each of $R$ pairs at distance at least $L$
consumes at least $RL$ units of edge capacity. The linear computation
of Proposition~\ref{prop:long} uses $O(R)$ transmissions. Its error
can affect every output, but has rank only $O(R/L)$.
By Lemma~\ref{lem:repair}, a second execution and $O(R/L)$ paths
of length $L$ suffice to correct the error after discarding
$O(R/L)$ pairs. Every retained pair gets its message exactly,
and the total cost remains linear in $R$.

The bounds do not determine the sharp multiplicative constant.
Can the same logarithmic advantage be attained if the maximum
degree is bounded independently of $k$?

\section*{AI disclosure}
The construction and the proofs in this paper were
developed with assistance from large language
models (ChatGPT and Claude). The author has checked all
contents of the paper.

\bibliographystyle{plain}
\bibliography{bib/references}
\clearpage
\appendix
\section{The geometric rank estimate}\label{app:geometry}

We prove Theorem~\ref{thm:rank} by counting codewords on the actual
$\mathrm{SL}_2$ graph. The key is to realize its stars as curves on a
surface. The degree bound on a star then becomes a bound on the pole of
a section at a single point. We first construct the surface and show why
the main term in the dimension is $a(a-Q)N$. The remaining work is to
control the cost, in Euler characteristic, of extending certain line
bundles across the boundary.

\paragraph{Parameters and proof map.}
Only in this appendix, $k=\overline{\mathbb F}_2$ denotes the constant
field, not the number of sessions. We retain $K=\mathbb F_{D^s}$,
$D=Q^2=2a$ and $b=Q/2$. We use $Q=2^h\ge16$ as a convenient
sufficient hypothesis throughout the geometric argument, without
claiming a sharp threshold. The network in Section~\ref{sec:graph}
uses $Q=64$. The condition $s\ge2$ lets us compare two distinct
conjugates of $t^b$ in Section~\ref{sec:geo-integrality}.

Write $Z$ for the smooth projective surface, $U$ for the open part
containing the complete grid $\Gamma$, and $B_{\Gamma}$ for its
half-grid class, $2B_{\Gamma}\sim\Gamma$. On $U$ a pair $(i,j)$
records the prescribed pole bounds at the horizontal and vertical
ends (a negative bound requires a zero). Lemma~\ref{lem:geo-evaluation}
turns any line bundle with restriction $(Q-1,Q-1)$ into a lower bound
on the code dimension. Here are the three candidates, obtained from
the Frobenius filtration in Section~\ref{sec:geo-translates}.
\begin{center}
\begin{tabular}{@{}llll@{}}
\toprule
Bundle & On $U$ & After correction & On $U$ after correction \\
\midrule
$B_X$  & $(-1,Q)$    & $B_X+Z_P$  & $(Q-1,Q-1)$ \\
$B'_P$ & $(Q,-1)$    & $B'_P+Z_X$ & $(Q-1,Q-1)$ \\
$C$    & $(Q-1,Q-1)$ & $C$        & $(Q-1,Q-1)$ \\
\bottomrule
\end{tabular}
\end{center}
The three initial Euler characteristics sum to at least zero
by \eqref{eq:geo-3.2}. To bound the loss in their sum, we compute
the self-intersections of $Z_P,Z_X$ exactly but need only upper
bounds on $Z_P\gamma_X,Z_X\gamma_P$ and the sign $Z_XZ'_0\ge0$;
see \eqref{eq:geo-6.3}--\eqref{eq:geo-6.4}. Here $\gamma_X,\gamma_P$
measure differential orders, and $Z'_0=B'_P-B_P$ is effective.
The first correction removes the contributions from the two
original lines at infinity. Among the exceptional curves, the only
ones that can then contribute are indexed by the following slopes
($\xi=v(P-P_0)/v(1/X)-Q$ at a horizontal end, with $X,P$
exchanged at a vertical end):
\begin{itemize}
\item At the $Q$-th exceptional curve of each end ($\xi=0$),
the combined intersection weights are nonnegative. Only here do we
substitute one-sided bounds for the normalized differential orders:
$(Q,0)$ for $(\gamma_X,\gamma_P)$ at a horizontal end and $(0,Q)$
at a vertical end.
\item At the critical rays $\xi_j=Q/j$ for $1\le j\le s$, the
weights can have either sign. The exact orders in \eqref{eq:geo-5.7}
give the cancellations needed in Section~\ref{sec:geo-correction}.
\end{itemize}
The total loss is then at most $\mathcal E_s=QND^{1-s}/(D-1)$, so
at least one candidate has Euler characteristic at least
$-\mathcal E_s/3$.

\subsection{The grid and a smooth projective model}\label{sec:geo-model}

Base extension from $F=\mathbb F_D$ to $k$
does not change matrix ranks. On the grid, change variables to
\[
 X=x^a,\qquad P=p^b \qquad (x,p\in F).
\]
These are permutations of $F$, and $X^2=x$, $P^2=p^Q$ there. Squaring
every edge value sends the code with polynomials of degree $<a$ in
$X$ on left stars and in $P$ on right stars to the original code in
$x,p^Q$. This map is a semilinear isomorphism: on each star the
coefficients are squared, and taking square roots of all the values
and coefficients gives the inverse. We write $m$ for their common
dimension. Recall that $n=a^2N$ and $r_0=n-m$.

\paragraph{A cover with the required incidences.}
Set $c=2Q$, $d_i=t^{bD^i}$ and $c_i=t^{aD^i}$, with indices modulo
$s$. Brackets denote entrywise powers. Over the affine $(X,P)$-plane
take matrices $g_i,h_i$ of determinant one satisfying
\begin{equation}\label{eq:geo-grid}
 h_i=V_{c_iP^Q}T_X g_i^{[Q]},\qquad
 g_{i+1}=T_{X^Q}V_{d_{i+1}P} h_i^{[Q]} .
\end{equation}
Eliminating either set of matrices gives
\begin{equation}\label{eq:geo-recurrences}
 \begin{aligned}
 g_{i+1}&=T_{X^Q}V_{d_{i+1}(P^D+P)}T_{X^Q}g_i^{[D]},\\
 h_{i+1}&=V_{c_{i+1}P^Q}T_{X^D+X}V_{c_{i+1}P^Q}h_i^{[D]} .
 \end{aligned}
\end{equation}
Here $c_i^Q=d_{i+1}$ and $d_i^Q=c_i$. Each recurrence together
with the formula for the eliminated matrices recovers
\eqref{eq:geo-grid}.

The cover is finite and \'etale. Indeed, before imposing the determinant,
one trip around the first recurrence gives $g_0=M g_0^{[D^s]}$ with
$M$ regular and of determinant one. Each $D^s$-th power of a coordinate
of $g_0$ is thus a linear combination of the four coordinates; monomials
with every exponent below $D^s$ span the coordinate algebra as a module.
The Jacobian of $g_0-Mg_0^{[D^s]}$ with respect to these four
coordinates is the identity.
Finally, the determinant satisfies $z^{D^s}=z$, so the locus $z=1$
is open and closed. All later determinants are then one as well.

At $X=x^a,P=p^b$, the solutions are precisely
\[
 g_i=g^{[bD^i]},\qquad h_i=u^{[aD^i]},
 \qquad g\in \mathrm{SL}_2(K),\quad u=V_{tp}T_xg .
\]
Indeed, along the entire horizontal line $P=P_0\in F$ the first
recurrence reduces to $g_{i+1}=g_i^{[D]}$, independently of $X$:
the middle shear is the identity and the two outer shears cancel.
Periodicity gives $g_0^{[D^s]}=g_0$, so all entries of $g_0$ lie in
$K=\mathbb F_{D^s}$. Taking the unique entrywise $b$-th root in $K$
gives $g$ of determinant one. Thus over this line the cover splits
into $N$ copies of the line, with constant $g_i$ on each copy.
The same argument applied to the second recurrence splits the cover
over $X=X_0\in F$, with constant $h_i$ there. At a crossing,
$P^Q=p^a$, $X=x^a$ and $bQ=a$, so the first equation of
\eqref{eq:geo-grid} identifies $h_i$ with $(V_{tp}T_xg)^{[aD^i]}$.
The intersections of the split lines are therefore exactly the edges
of the graph, with horizontal and vertical lines representing left
and right stars, respectively. As the base affine plane is connected,
the degree of the finite \'etale cover is $N$ everywhere.

\paragraph{Keeping all the stars complete.}
Start with $\mathbb P^1_X\times\mathbb P^1_P$. At each horizontal
end $(\infty,P_0)$ blow up $c$ times, always at the point where the
strict transform of the grid line meets the newest exceptional curve.
Do the same at every vertical end $(X_0,\infty)$. The last horizontal
chart has coordinates
\[
 T=1/X,\qquad P-P_0=T^{2Q}z .
\]
Writing $G=P^D+P$ locally, the first recurrence in
\eqref{eq:geo-recurrences} has off-diagonal entries $d_{i+1}G/T^{2Q}$
and $d_{i+1}G$, and both diagonal entries are $1+d_{i+1}G/T^Q$.
Since $G=T^{2QD}z^D+T^{2Q}z$, these matrices extend regularly, have
determinant one and restrict to the identity along $z=0$. The same
finite \'etale construction using the $g_i$ alone extends the cover
through this chart. The second recurrence does so at the vertical
ends using the $h_i$. Let $U_b$ be the union of the affine plane
and the two sets of terminal charts on the base, and $U$ the resulting
cover. The extensions agree by normalization: a finite \'etale cover
of a smooth chart is normal and is determined by the product of its
generic function fields. In particular every split affine grid line
acquires its point at infinity inside $U$.

We will further blow up intersections of boundary components on the
base to realize finitely many specified rational slopes. Their centers
lie outside $U_b$. Denote the refined smooth projective base by $Y'$
and its normalization in the product of the above finite separable
function fields by $Z_{\mathrm{nor}}$. The normalization is finite
since the base is of finite type over a field. Its inverse image of
$U_b$ is precisely $U$, hence smooth. Each component of
$Z_{\mathrm{nor}}$ is a normal projective surface, regular in
codimension one, with normal completed local rings by excellence.
Lipman's theorem \cite[Tags 0BGP and 0ADX]{stacks} gives a resolution
$Z\to Z_{\mathrm{nor}}$ by normalized blowups over the finitely many
singular points of the original normalization. This projective
modification is an isomorphism over the original regular locus, so
we may regard $U$ as an open subset of $Z$. Since $k$ is perfect,
the regular surface $Z$ is smooth over $k$. Each prime divisor on
$Z$ either meets $U$ or lies over $Y'\setminus U_b$.

Neither connectedness nor a Galois hypothesis on the cover is needed.
Every nonempty component on the affine chart has open and closed image
by finite \'etaleness. Consequently each component of $Z$ dominates
the base and contains lifts of every grid line. The degrees of the
components sum to $N$. We add intersection numbers and Euler
characteristics over the components and perform all valuation
calculations separately on each one.

\paragraph{Divisor conventions.}
Let $E_X,E_P$ be the sums on $U$ of the terminal divisors over the
horizontal and vertical ends, respectively, and write $(i,j)$ for
$iE_X+jE_P$ or its associated invertible sheaf on $U$. Use $H_X,H_P$
for the total pullbacks to $Z$ of the original two infinity fibers.
Let $\Gamma_H,\Gamma_V$ denote the sums of the strict transforms
upstairs of all horizontal and vertical grid lines, and put
$\Gamma=\Gamma_H+\Gamma_V$. Each sum consists of $DN$ disjoint
projective lines contained in $U$. Every line $\ell$ has
$\ell^2=-c$: each of the $c$ blowups decreases the initial
self-intersection zero by one, and the \'etale lift maps $\ell$
isomorphically to its image with pulled-back normal bundle.
It meets the other family transversely in $D$ points. The restriction
of $(i,j)$ has degree $i$ on a horizontal line and $j$ on a vertical
one. The simple affine zeros and the orders in the terminal charts give
\begin{equation}\label{eq:geo-1.1}
 \begin{aligned}
 \operatorname{div}_U(P^D+P)&=\Gamma_H+cE_X-DE_P,\\
 \operatorname{div}_U(X^D+X)&=\Gamma_V+cE_P-DE_X.
 \end{aligned}
\end{equation}
In particular $\Gamma\sim(D-c,D-c)$ on $U$; this is not yet a
linear equivalence on $Z$.

We identify a Cartier divisor with its line bundle in additive
notation, write $\chi$ for coherent Euler characteristic, and take
$K_Z=\operatorname{div}(dX\wedge dP)$. The two-form is nonzero
on each component by \'etaleness on the affine part.
For any integral divisors $M,L$ on $Z$, surface Riemann--Roch
\cite[Chapter V, Theorem 1.6]{hartshorne} gives
\begin{equation}\label{eq:geo-rr}
 \chi(M+L)-\chi(M)=L\cdot(M-K_Z/2)+L^2/2 .
\end{equation}
The halves concern rational intersection numbers, not operations in
$k$. For a smooth very ample curve $L$ this follows by restricting
$M+L$ to $L$, applying curve Riemann--Roch and using adjunction.
Writing an arbitrary class as a difference of two smooth very ample
divisors and applying the first case twice proves the formula in
general. Such representatives exist by a sufficiently ample twist and
Bertini over the infinite field $k$ \cite[Tag 0FD4]{stacks}.

\subsection{Divisibility at the boundary}\label{sec:geo-integrality}

The first issue is integrality. The rational divisors we use on the
base need not have integral coefficients, but their pullbacks must.
Throughout this subsection $v$ is a divisorial valuation of a component
of $Z$, with value group $\mathbb Z$ and center in $Z\setminus U$.
We also allow valuations obtained by further blowups over this closed
set. We claim that
\begin{equation}\label{eq:geo-divides}
 Q\mid v(P^D+P),\qquad Q\mid v(X^D+X).
\end{equation}
We will also need stronger divisibility in certain sectors.

At a horizontal end $(\infty,P_0)$ let
\[
 T=1/X,\qquad A=v(T)>0,\qquad l=v(P-P_0)>0 .
\]
Then $v(P^D+P)=l$, $v(X^D+X)=-DA$, and $l<2QA$.
Indeed, if $l\ge2QA$ then $z=(P-P_0)/T^{2Q}$ is integral, putting
the center in the retained terminal chart, even at equality. For
$X=\infty$ with $P$ finite off the grid, $P^D+P$ is a unit.
At $(\infty,\infty)$ both pole orders are multiples of $D$.
The corresponding statements with the axes exchanged account for
all remaining centers. Thus \eqref{eq:geo-divides} reduces to
the assertion $Q\mid l$ at a grid end. More precisely, we show that
\[
 l<QA\ \Longrightarrow\ D\mid l,\qquad
 l>QA\ \Longrightarrow\ D\mid (2QA-l).
\]
We keep the unit factors of the local functions throughout the argument.

\paragraph{A cyclic equation in the completed field.}
Temporarily use the local symbols $m=T^Q$ and $G=P^D+P$ in place of
the code dimension and the group. In the completion at $v$ let
\[
 M_i=
 \begin{pmatrix}
  1+d_{i+1}G/m & d_{i+1}G/m^2\\
  d_{i+1}G & 1+d_{i+1}G/m
 \end{pmatrix}.
\]
We have the determinant-one solution $g_{i+1}=M_i g_i^{[D]}$.
Any cyclic solution in columns $s_{i+1}=M_i s_i^{[D]}$, even one
constructed in an extension of the completion, lies in the original
completion. Indeed $r_i=g_i^{-1}s_i$ satisfies
$r_{i+1}=r_i^{[D]}$, hence $r_i\in\mathbb F_{D^s}^2$. If the first
column is nonzero, complete $r_0$ to a determinant-one basis over
$\mathbb F_{D^s}$ and apply successive entrywise $D$-th powers.
Multiplication by the $g_i$ then gives a cyclic second column in the
original field, with determinant one at every step.

Suppose $s_i=(v_i,w_i)^\top$ with all $v_i\ne 0$. The second
column is $(0,1/v_i)^\top+\lambda_i s_i$. Comparing first coordinates
in its recurrence yields
\begin{equation}\label{eq:geo-2.1}
 \lambda_i^D+\lambda_{i+1}=\xi_i,\qquad
 \xi_i=\frac{d_{i+1}G}{m^2v_i^Dv_{i+1}} .
\end{equation}
If all $\xi_i$ have pole order at most $L>0$, all $\lambda_i$
have pole order at most $L/D$. Otherwise a maximal pole order $H>L/D$
would give an uncancellable pole of order $DH$ on the left.
Consequently any constant linear combination of the $\xi_i$ with
pole order strictly greater than $L/D$ has pole order divisible by $D$.
Indeed, for coefficients $\alpha_i\in k$,
\[
 \sum_i\alpha_i\xi_i
   =\left(\sum_i\alpha_i^{1/D}\lambda_i\right)^D
      +\sum_i\alpha_i\lambda_{i+1}.
\]
The second term has pole order at most $L/D$, and the first term
is a $D$-th power in the original complete field. This argument uses
perfection of the constants, not of the residue field.

\paragraph{Lifting a cyclic residue solution.}
Both sectors below use the following observation. Over a complete
valued field, collect the unknown columns for all indices into one
vector $w$ and let $\Psi$ be the simultaneous update. With integral
coefficients it has the form $\Psi(w)=M w^{[D]}+b_0$, the cyclic
shift being included in $M$. For the minimum coordinate valuation
$v_*$, the Frobenius identity gives
\[
 v_*(\Psi(w)-\Psi(w'))\ge D\,v_*(w-w').
\]
Start with an integral lift $w_0$ of a residue vector that solves
the reduced system, and set $w_{j+1}=\Psi(w_j)$. Thus $w_1$ and
$w_0$ have the same reduction, so $v_*(w_1-w_0)>0$. Successive differences
have valuations tending to infinity. Completeness and continuity
give a fixed point in that residue class. Two distinct fixed points in
the class would have a finite positive difference valuation at least
$D$ times itself, which is impossible. The same proof applies in any
finite extension, with the extended valuation.

\paragraph{The sector $QA<l<2QA$.}
Put $s_i=(u_i,mz_i)^\top$. Then
\begin{equation}\label{eq:geo-small-column}
 \begin{aligned}
 u_{i+1}&=(1+d_{i+1}G/m)u_i^D
                  +d_{i+1}(G/m)m^{D-1}z_i^D,\\
 z_{i+1}&=d_{i+1}(G/m)u_i^D
                  +(1+d_{i+1}G/m)m^{D-1}z_i^D .
 \end{aligned}
\end{equation}
All coefficients are integral and $u_i=1,z_i=0$ solves the system
modulo the maximal ideal. Take the unique lift just described.
Thus $v_i=u_i$ is a unit and each $\xi_i$ has pole order
$L=2QA-l>0$. Applying the preceding argument to a single term gives
\begin{equation}\label{eq:geo-2.2}
 D\mid(2QA-l),\qquad Q\mid l .
\end{equation}
We do not infer $D\mid l$ in this sector.

\paragraph{The sector $0<l<QA$.}
Here we must recover a second pole order: the first one alone does
not force the desired divisibility. Write $p=QA-l$ and take $\beta^{D-1}=m/G$ in a finite extension,
extending $v$ without renormalizing it. Thus $v(\beta)=p/(D-1)$.
The purpose of this scaling is to keep both coordinates integral
after removing their different leading powers of $m$. In particular
the coefficient of $u_i^D$ in the first equation will reduce to a
nonzero constant, so a nonzero residue solution can be lifted.
With $s_i=(\beta u_i,\beta m z_i)^\top$ the equations become
\[
 \begin{aligned}
 u_{i+1}&=(\beta^{D-1}+d_{i+1})u_i^D+d_{i+1}m^{D-1}z_i^D,\\
 z_{i+1}&=d_{i+1}u_i^D+(\beta^{D-1}+d_{i+1})m^{D-1}z_i^D.
 \end{aligned}
\]

Choose nonzero $C_i\in k$ with $C_{i+1}=d_{i+1}C_i^D$ cyclically;
the last condition on $C_0$ asks for a $(D^s-1)$-st root of a
nonzero constant. Here the reduced equations are
$\bar u_{i+1}=\bar z_{i+1}=d_{i+1}\bar u_i^D$ since both
$\beta^{D-1}$ and $m^{D-1}$ have positive valuation. The chosen
residues $\bar u_i=\bar z_i=C_i$ solve them, so the same iteration
as above gives a unique lift in that residue class.

We keep the first correction because the constant terms will cancel
when we compare two indices of the cyclic system. Below $O(v>p)$ denotes an element
of valuation greater than $p$. As $v(m^{D-1})>p$, the first iterate
differs from the constants by terms of valuation at least $p$ and
subsequent differences have valuation strictly greater than $p$. Thus
\[
 u_{i+1}=C_{i+1}(1+\beta^{D-1}/d_{i+1})+O(v>p).
\]

Substitute $v_i=\beta u_i$ in \eqref{eq:geo-2.1}. Using
$G=m/\beta^{D-1}$, $C_{i+1}=d_{i+1}C_i^D$, and characteristic two,
we obtain the following expansion. The first correction from
$u_i^D$ is already beyond the desired precision; only the reciprocal
of $u_{i+1}$ contributes a term at order $p$. Its sign is positive
because the field has characteristic two.
\[
 \begin{aligned}
 \xi_i&=m^{-1}\beta^{-2D}C_i^{-2D}
          \bigl(1+\beta^{D-1}/d_{i+1}+O(v>p)\bigr),\\
 L&=QA+2Dp/(D-1).
 \end{aligned}
\]

Here $L$ is the common pole order. Although this expansion was
computed in an extension, the column argument above puts the $v_i$
and $\xi_i$ in the original field. The $d_i$ are distinct because
$t$ has degree $s$ over $F$ and $b$ is a power of two. Since $s\ge2$,
choose distinct $i,j$.

The leading terms of
$C_i^{2D}\xi_i+C_j^{2D}\xi_j$ cancel, but the terms in
$\beta^{D-1}$ do not. This combination has pole order
\[
 L-p=QA+\frac{D+1}{D-1}p>L/D .
\]
Hence $D\mid (L-p)$ in the original integer valuation. Multiplying
by $D-1$ gives $D\mid 2DQA-(D+1)l$, which proves $D\mid l$.
On the dividing ray $l=QA$ the required $Q\mid l$ holds directly.

\paragraph{The other axis and the extra denominators.}
For a vertical end let $S$ exchange the two rows and set
$\widetilde g_i=\operatorname{diag}(c_i^{-1/2},c_i^{1/2})S h_i$.
Since $c_{i+1}=c_i^D$, the recurrence for $\widetilde g_i$ has
matrix
\[
 T_{P^Q}V_{c_{i+1}(X^D+X)}T_{P^Q}.
\]
The determinant remains one in characteristic two. Thus the same
argument applies with $m=P^{-Q}$, $G=X^D+X$ and the $c_i$ in
place of the $d_i$. This proves \eqref{eq:geo-divides}.

In the sector $0<l<QA$, the valuation $v(\beta u_i)=p/(D-1)$
belongs to $\mathbb Z$ by descent of the first column. So $D-1$
divides $p$. The preceding pole-order argument applied to a single
$\xi_i$ gives $D\mid L$ and hence $D\mid QA$. As $D=Q^2$ this
says $Q\mid A$. Together with $D\mid l$ it gives $D\mid p$.
If $X$ has a pole and $P$ is not at a finite grid value, put instead
$l=v(P^D+P)\le0$, again with $p=QA-l$. Both $\beta^{D-1}$ and
$m^{D-1}$ still have positive valuation. The unit lift in the
preceding scaled recursion, without its second-order expansion,
gives the very same leading pole order $L$. Therefore
$D-1\mid p$ and $Q\mid A$ also here. In particular at the corner
$(\infty,\infty)$, with $A=v(1/X)$ and $\eta_P=v(1/P)$, we have
\begin{equation}\label{eq:geo-2.3}
 D-1\mid QA+D\eta_P,\qquad D-1\mid QA+\eta_P ,
\end{equation}
the second assertion following by reduction modulo $D-1$.

\subsection{The half-grid and the Frobenius filtration}\label{sec:geo-translates}

We return to the global notation. The following are integral Cartier
divisors on $Z$:
\[
 A_H=\frac{\Gamma_H-\operatorname{div}(P^D+P)}{Q},\qquad
 A_V=\frac{\Gamma_V-\operatorname{div}(X^D+X)}{Q},\qquad
 B_{\Gamma}=\frac Q2(A_H+A_V).
\]
Indeed, \eqref{eq:geo-1.1} gives integrality on $U$ and
\eqref{eq:geo-divides} gives it at all remaining prime divisors;
$Z$ is smooth. On $U$ their respective restrictions are
$(-2,Q),(Q,-2),(a-Q,a-Q)$. Moreover $2B_{\Gamma}\sim\Gamma$ on $Z$,
since the difference is principal.

\begin{lemma}[From a line bundle to a code]\label{lem:geo-evaluation}
For every line bundle $L$ on $Z$ with $L|_U\simeq(Q-1,Q-1)$,
\begin{equation}\label{eq:geo-3.1}
 m\ \ge\ a(a-Q)N+\chi(L).
\end{equation}
\end{lemma}
\begin{proof}
For a grid line $\ell$, taking determinants in the conormal
sequence gives $\omega_\ell=(\omega_Z\otimes\mathcal O_Z(\ell))|_\ell$.
Since $\ell$ is a projective line and $\ell^2=-c$, adjunction gives
$K_Z\cdot\ell=c-2$.
Counting intersections as above,
\[
 \Gamma^2=2D(D-c)N,\qquad K_Z\cdot\Gamma=2D(c-2)N,\qquad
 L\cdot\Gamma=2D(Q-1)N.
\]
Substitute $B_{\Gamma}\equiv\Gamma/2$ in \eqref{eq:geo-rr}:
\[
 \chi(L+B_{\Gamma})-\chi(L)
 =\tfrac12\Gamma\cdot L-\tfrac14\Gamma\cdot K_Z+\tfrac18\Gamma^2
 =a(a-Q)N .
\]
The first two terms cancel because $c=2Q$. The inequalities used
in both vanishing arguments below are $D-c=Q(Q-2)>0$ and
$2Q-a-1=-Q(Q-4)/2-1<0$. These two numerical inequalities alone
hold for $Q\ge4$; we retain the standing assumption $Q\ge16$.
On every grid line $K_Z-L-B_{\Gamma}$ has degree $c-2-(a-1)=2Q-a-1<0$.
A section must therefore vanish
on every such line, so it remains a section after subtracting the
reduced Cartier divisor $\Gamma$. Each subtraction lowers the degree
on each line by $D-c>0$. Iteration gives no nonzero section: each
component contains a grid line, and a nonzero rational section on
that component has finite order along that line. Serre duality
\cite[Chapter III, Section 7]{hartshorne} identifies $H^2(Z,L+B_{\Gamma})$
with the dual of $H^0(Z,K_Z-L-B_{\Gamma})$, so $H^2(Z,L+B_{\Gamma})=0$.

Fix an isomorphism $(L+B_{\Gamma})|_U\simeq(a-1,a-1)$. It realizes a section
on $U$ as a rational function regular on the affine cover with poles
bounded by $a-1$ at the terminal divisors. Along each horizontal or
vertical line the resulting function is a polynomial of degree at most
$a-1$ in the affine coordinate $X$ or $P$. The trivialization is shared
at the crossings, so evaluation there gives a codeword. If all the
values vanish, the $D>a-1$ distinct evaluation points on each line
force its polynomial to vanish identically. After subtracting $\Gamma$
the new degree on each line is $a-1-(D-c)=2Q-a-1<0$. Repeating the
same subtraction argument proves injectivity. Thus
$m\ge h^0(Z,L+B_{\Gamma})\ge\chi(L+B_{\Gamma})$, as required.
\end{proof}

\paragraph{Three line bundles from one filtration.}
Let $\mathrm{Fr}$ be the absolute squaring Frobenius and
$\mathcal F=\mathrm{Fr}_*\mathcal O_Z$. It is locally free of rank
four: $Z$ is smooth of dimension two over a perfect field, so the
relative Frobenius is finite flat \cite[Tag 0FW2]{stacks}, and locally
in \'etale coordinates $u,v$ the basis over squares is $1,u,v,uv$.
In particular $1,X,P,XP$ form a basis over the square subfield on
each function field, since the affine cover is \'etale.
Filter $\mathcal F$ by intersecting it with the generic spans of
successive initial segments of this ordered basis. This produces a
saturated flag whose first term is $\mathcal O_Z$: a rational function
whose square is regular is regular by normality. The three following
quotients are torsion-free of rank one. On a smooth surface their
double duals are line bundles \cite[Tag 0B3N]{stacks},
denoted $B_X,B'_P,C$, and the
cokernels of the inclusions into these double duals have finite
length. Since Frobenius is finite and only twists the scalar structure
on cohomology by an automorphism of $k$,
$\chi(\mathcal F)=\chi(\mathcal O_Z)$. Additivity and the nonnegative
lengths of these cokernels give
\begin{equation}\label{eq:geo-3.2}
 0\le \chi(B_X)+\chi(B'_P)+\chi(C).
\end{equation}

\paragraph{The divisors of the rational basis vectors.}
Use the images of $X,P,XP$ as rational sections of the three line
bundles. For a rational one-form, its order at a prime divisor means
the minimum valuation of its two coefficients in a regular basis of
differentials at the generic point. We claim that
\[
 B_X=\tfrac12\operatorname{div}(dX).
\]
Indeed, at the relevant discrete valuation ring take a uniformizer
$T_0$ and lift a separating parameter of its residue field to a unit $Z_0$.
The residue field is a function field of one variable over the
perfect field $k$. Thus $dT_0,dZ_0$ are a basis of regular
differentials and the coordinates are \'etale near the generic point.
In particular $1,T_0,Z_0,T_0Z_0$ form a basis for the local
Frobenius module. Write
\[
 X=x_0^2+T_0x_1^2+Z_0x_2^2+T_0Z_0x_3^2
\]
in the function field. Scalar multiplication by $r$ in the
Frobenius module is multiplication by $r^2$ on the underlying
functions, so these four $x_i$ are the module coordinates. A
function is regular at this prime divisor exactly when its four
coordinates are integral. In the quotient by the first flag term,
the order of $X$ on its saturated line is therefore
$\alpha=\min_{1\le i\le3}v(x_i)$. On the other hand
\[
 dX=(x_1^2+Z_0x_3^2)\,dT_0+(x_2^2+T_0x_3^2)\,dZ_0 .
\]
There is no leading cancellation in the first coefficient because
$\overline Z_0$ is not a square, nor in the second because the
valuations of the two nonzero terms have opposite parity. The
order of $dX$ is therefore twice the stated minimum.

Starting the flag with $1,P$ instead yields
$B_P=\tfrac12\operatorname{div}(dP)$. To compute the actual third
quotient, put $\varepsilon_1=T_0$, $\varepsilon_2=Z_0$,
$\varepsilon_3=T_0Z_0$ and write
$P=p_0^2+\sum_{i=1}^3p_i^2\varepsilon_i$. The coefficient of $B_P$
is $\beta=\min_{1\le i\le3}v(p_i)$. That of $B'_P$ is
\[
 \beta'=\max_{\lambda\in k(Z_\nu)}
              \min_{1\le i\le3}v(p_i+\lambda x_i),
\]
where $Z_\nu$ is the component under consideration and $v(0)=+\infty$.
Indeed, choose $j$ with $v(x_j)=\alpha$. The saturated line in the
three nonconstant coordinates is generated by $(x_i/x_j)_i$,
whose $j$-th coordinate is one. Projection along it onto the other
two coordinates gives the representative with $\lambda=p_j/x_j$.
This projection is integral, so it cannot decrease the minimum
valuation of any representative. The displayed maximum is thus
attained, and is finite because $1,X,P$ are independent over squares.
Taking $\lambda=0$ gives $\beta'\ge\beta$, hence
\[
 B'_P=B_P+Z'_0,\qquad Z'_0\ge0 .
\]
There is no correction on the affine chart. On the horizontal
terminal chart with $X=T^{-1}$ and $P=P_0+T^{2Q}z$,
\[
 dX=T^{-2}dT,\qquad dP=T^{2Q}dz .
\]
Modulo constants the first two rational sections have nonconstant
terms $(T^{-1})^2T$ and $(T^Q)^2z$. After removing the earlier
terms, $XP$ leaves $(T^{Q-1})^2Tz$. Hence the three successive
orders are $-1,Q,Q-1$. Exchanging the axes gives $Q,-1,Q-1$
at a vertical end. We have proved
\[
 B_X|_U=(-1,Q),\qquad B'_P|_U=B_P|_U=(Q,-1),\qquad
 C|_U=(Q-1,Q-1).
\]
In particular $Z'_0$ is supported entirely on $Z\setminus U$.

\paragraph{Two initial translates.}
Set
\[
 Y_P=A_V+H_P,\qquad Y_X=A_H+H_X .
\]
Their restrictions are $(Q,-1)$ and $(-1,Q)$, respectively.
Numerically $A_V\equiv\Gamma_V/Q$, $A_H\equiv\Gamma_H/Q$;
in particular both are orthogonal to each curve outside $U$.
The intersections
\[
 A_V^2=-cDN/Q^2=-2QN,\qquad A_V\cdot H_P=DN/Q=QN,\qquad H_P^2=0
\]
give $Y_P^2=0$, and symmetrically $Y_X^2=0$.
As the pullbacks $H_X,H_P$ are nef, $Y_X\cdot Z'_0\ge0$.
Thus $C,B_X+Y_P,B'_P+Y_X$ all restrict to the required class
of Lemma~\ref{lem:geo-evaluation}. By \eqref{eq:geo-rr},
\begin{equation}\label{eq:geo-3.3}
 \begin{aligned}
 \chi(B_X+Y_P)&=\chi(B_X)-\tfrac12 Y_P\cdot(K_Z-2B_X),\\
 \chi(B'_P+Y_X)&\ge\chi(B'_P)-\tfrac12 Y_X\cdot(K_Z-2B_P).
 \end{aligned}
\end{equation}
The degree of $K_Z-2B_X$ on a vertical grid line is
$(c-2)-2Q=-2$, so
\begin{equation}\label{eq:geo-3.4}
 A_V\cdot(K_Z-2B_X)=-2QN .
\end{equation}
The other summand $H_P$ of $Y_P$ can be represented by the pullback
of a general horizontal fiber. The divisor $K_Z-2B_X$ is zero on
the affine part. Curves contracted to points on the original base
have zero intersection with $H_P$ by projection, and a general
horizontal fiber avoids $P=\infty$. Thus only the components over
the generic point of $X=\infty$ can contribute to
$H_P\cdot(K_Z-2B_X)$.

\paragraph{The estimates required of the corrected translates.}
We will replace $Y_P,Y_X$ by integral divisors $Z_P,Z_X$ with
unchanged restrictions to $U$. Set
\[
 \gamma_X=(K_Z-2B_X)/2,\qquad \gamma_P=(K_Z-2B_P)/2 .
\]
By \eqref{eq:geo-rr}, the change in $\chi(B_X)$ is
$Z_P^2/2-Z_P\cdot\gamma_X$, while the change in $\chi(B'_P)$
is $Z_X^2/2-Z_X\cdot\gamma_P+Z_X\cdot Z'_0$.
To keep the loss within the rank budget it would suffice to prove
\begin{equation}\label{eq:geo-3.5}
 \begin{aligned}
 Z_P^2/2-Z_P\cdot\gamma_X &\ge -O_Q(N/s),\\
 Z_X^2/2-Z_X\cdot\gamma_P &\ge -O_Q(N/s),\\
 Z_X\cdot Z'_0 &\ge -O_Q(N/s).
 \end{aligned}
\end{equation}
We will obtain stronger, explicit estimates. The last term must be
controlled because the filtration uses $B'_P$, not $B_P$.

For that purpose we record the coefficientwise inequalities
\begin{equation}\label{eq:geo-3.6}
 0\le 2Z'_0\le K_Z-2B_X-2B_P .
\end{equation}
At a prime divisor use the maximizing $\lambda$ above and put
$P^*=P+\lambda^2X$. In characteristic two,
\[
 dP^*=dP+\lambda^2dX
     =\sum_{i=1}^3(p_i+\lambda x_i)^2d\varepsilon_i .
\]
Each $d\varepsilon_i$ is regular. Thus $dP^*$ has order at least
$2\beta'$, and $dX$ has order $2\alpha$. Their wedge is unchanged:
$dX\wedge dP^*=dX\wedge dP$. Its order is at least
$2\alpha+2\beta'$, including when either order is negative.
This gives $K_Z\ge 2B_X+2B'_P$ and proves \eqref{eq:geo-3.6}.
In particular, at every prime divisor where
$K_Z-2B_X-2B_P$ has coefficient zero, so does $Z'_0$.

\subsection{Removing the two generic points at infinity}
\label{sec:geo-inner}

We first alter the two translates so that the components over the
original lines at infinity make no contribution to the differential
intersections.  This will leave a loss of order \(N\).  The second
alteration, supported farther along the exceptional chains, recovers
all but an exponentially small fraction of that loss.

\subsubsection{An integral mixed correction}

First work on the base after the \(2Q\) blowups at each grid end,
before any further subdivision. Denote the strict transforms of the
two lines at infinity by \(I_X,I_P\) and those of the \(l\)-th
exceptional curves by \(E_l^H,E_l^V\), according to the axis.
At each horizontal end the curves
\[
 I_X,\ E_1^H,\ \ldots,\ E_{2Q}^H,\quad
 \text{the strict transform of the horizontal grid line}
\]
form a chain: successive curves meet transversely once and
nonconsecutive ones are disjoint. Each blowup inserts a new
exceptional curve of self-intersection \(-1\) between the grid line
and its previous neighbor. Thus \((E_l^H)^2=-2\) for \(l<2Q\),
since exactly one later blowup meets that curve, and
\((E_{2Q}^H)^2=-1\). The same description holds at a vertical end.
Only the first blowup at each of the \(D\) ends on an infinity
fiber meets that fiber, whose initial self-intersection was zero.
Hence \(I_X^2=I_P^2=-D\), while \(I_X I_P=1\) since the corner
\((\infty,\infty)\) was not blown up.

On this base take the rational divisor
\[
  \frac1Q I_X+
    \sum_{\text{horizontal ends}}\sum_{l=1}^{Q-1}
          \frac{Q-l}{D}E_l^H .
\]
Write \(\Delta_X\) for its pullback to \(Z\), and define
\(\Delta_P\) with the axes exchanged. All further blowups take
\emph{total} pullbacks of these divisors. At a horizontal end, set
\(A=v(T)\), \(l=v(P-P_0)\), with \(T=1/X\) as before. The coefficient
of \(\Delta_X\) is \((QA-l)_+/D\), where \(u_+=\max(u,0)\).
Indeed, the coefficients interpolate linearly in the valuation vector
between consecutive rays \((1,l)\). Equivalently, on the blowup
principalizing \((T^Q,P-P_0)\), subtract the order of this ideal from
\(Qv(T)\) and divide by \(D\). Away from the grid ends above
\(X=\infty\), the coefficient is \(A/Q\).

Define
\begin{equation}\label{eq:geo-4.1}
  W_P=\frac{D\Delta_X+Q\Delta_P}{D-1},
  \qquad \widehat Y_P=Y_P+W_P ,
\end{equation}
and define \(W_X,\widehat Y_X\) by symmetry. We need to check
integrality after division by \(D-1\). At a horizontal end with \(0<l<QA\),
Section~\ref{sec:geo-integrality} gives \(D\mid p\) and \(D-1\mid p\)
for \(p=QA-l\). The coefficients of \(W_P,W_X\) are
\(p/(D-1),p/(Q(D-1))\), respectively. Since \(\gcd(D,D-1)=1\),
we have \(D(D-1)\mid p\), hence \(Q(D-1)\mid p\) as \(D=Q^2\).
Both coefficients are therefore integral. For \(l\ge QA\) they
both vanish. At a non-grid point over \(X=\infty\) with \(P\)
finite, \(l=0\) and the coefficients are \(QA/(D-1)\) and
\(A/(D-1)\). Here \(D-1\mid QA\) gives \(D-1\mid A\) because
\(\gcd(Q,D-1)=1\). At the corner let \(\eta_P=v(1/P)\).
The coefficient of \(W_P\) is \((QA+\eta_P)/(D-1)\), integral by
\eqref{eq:geo-2.3}; the other coefficient follows by symmetry.
These divisors are supported outside
\(U\).

On the initial blown-up base, the only nonzero intersections of the
base divisor defining \(\Delta_X\) with the boundary curves are
\(-1\) on \(I_X\), \(1/Q\) on \(I_P\), and \(1/D\) on each \(E_Q^H\).
Indeed, the intersections with \(I_X\) and \(I_P\) are
\(-D/Q+D(Q-1)/D=-1\) and \(1/Q\), respectively. Put
\(\omega_l=(Q-l)_+/D\) along a horizontal chain, including \(\omega_0=1/Q\)
for \(I_X\). For \(1\le l<2Q\) the chain gives intersection
\(\omega_{l-1}-2\omega_l+\omega_{l+1}\), zero except for \(1/D\) at \(l=Q\).
At \(l=2Q\) both the last coefficient and its predecessor vanish.
Total pullback preserves these products under further subdivision:
the intersection with a strict transform is the original intersection
and that with any newly contracted curve is zero by projection.
Applying the projection formula \cite[Tag 0B0H]{stacks} on each
component of \(Z\) and summing their degrees to \(N\) gives
\[
 \Delta_X^2=\Delta_P^2=-N/Q,\qquad
 \Delta_X\Delta_P=N/D,\qquad
 H_P\Delta_X=N/Q,\qquad H_P\Delta_P=0.
\]
Both \(A_H\) and \(A_V\) are orthogonal to these corrections.
Expanding the square in \eqref{eq:geo-4.1} gives
\begin{equation}\label{eq:geo-4.2}
 W_P^2=-\frac{QN}{D-1},\qquad
 Y_P W_P=\frac{QN}{D-1},\qquad
 \widehat Y_P^2=\frac{QN}{D-1}.
\end{equation}
The base representative of \(\widehat Y_P-A_V=H_P+W_P\)
intersects \(I_X\) and \(I_P\) in
\[
  1+\frac{-D+1}{D-1}=0,\qquad
  \frac{D/Q-Q}{D-1}=0,
\]
respectively. Its only remaining nonzero boundary intersections are
\(1/(D-1)\) on each \(E_Q^H\) and \(1/(Q(D-1))\) on each \(E_Q^V\).
Thus the generic different along the two original lines is no longer
needed. It suffices to bound the transverse derivatives over these
two types of exceptional curves.

\subsubsection{The two transverse derivatives}

All differential divisors in this calculation are taken on the
same smooth model \(Z\), after all the specified subdivisions on the
base and the resolution upstairs. For a prime divisor \(E\) of \(Z\)
dominating a base curve \(C\), write \(e_E,f_E\) for the ramification
index and residue degree. Normalize its valuation by assigning value
one to a uniformizer of \(C\). Thus a divisor with coefficient \(d_E\)
at \(E\) has normalized coefficient \(d_E/e_E\). Its pushforward
coefficient along \(C\), divided by \(N\), is
\[
  \frac1N\sum_{E\mapsto C} f_E d_E
      =\sum_{E\mapsto C}\frac{e_E f_E}{N}\,\frac{d_E}{e_E}.
\]
The weights add to one: the integral closure of the discrete
valuation ring of \(C\) in the product of the covering fields is
finite torsion-free of rank \(N\), hence free. Modulo a uniformizer
its dimension over the base residue field is \(N\), and its local
factors have lengths \(e_E\) over their respective discrete valuation
rings, with residue degrees \(f_E\). The resolution does not change
these generic points. Curves mapping to points do not contribute to
the pushforward. No connectedness or Galois assumption is involved.

We need upper bounds on both \(\gamma_X\) and \(\gamma_P\). Let \(v\)
now denote the order at a prime divisor of \(Z\), or a positive
rescaling of that order, with divisor coefficients rescaled likewise.
On the function field \(L_Z\) of its component, write \(\partial_P\)
for differentiation fixing \(X\) and \(\partial_X\) for differentiation
fixing \(P\). They extend uniquely from \(k(X,P)\) by separability.
Then
\begin{equation}\label{eq:geo-4.3}
 \begin{aligned}
 v(K_Z-2B_X)&=\max_{f\in\mathcal O_v}\{-v(\partial_P f)\},\\
 v(K_Z-2B_P)&=\max_{f\in\mathcal O_v}\{-v(\partial_X f)\}.
 \end{aligned}
\end{equation}
Indeed, \(dX\wedge df=(\partial_P f)dX\wedge dP\).
For integral \(f\), the order of the left side is at least the
order of \(dX\), namely \(2v(B_X)\). Equality holds for one of a
uniformizer and a lift of a separating residue parameter: their
differentials form a regular basis, and wedging with them reads off
the two coefficients of \(dX\) up to sign. This proves the first
formula. Wedging with \(dP\) instead proves the second. These are
identities at prime divisors \emph{on \(Z\)}; one cannot use
the coefficients on \(Z\) unchanged at a new exceptional valuation.

At a horizontal end put \(T=1/X\), \(y=(P-P_0)/T^Q\).
Above the generic point of \(E_Q^H\), normalize by \(v(T)=1\).
Here \(y\) has transcendental residue, which we also write as \(y\).
In the completed branch
\(\widehat L\) of \(L_Z\), the closure of \(k(T,y)\) is
\(K_b=k(y)((T))\): every nonzero rational function of \(y\)
is a unit and \(T\) is the uniformizer on the base. The identities
on \(k(T,y)\) are
\[
   \partial_P=T^{-Q}\partial_y,\qquad
   \partial_X=T^2\partial_T ,
\]
where \(\partial_T\) fixes \(y\); indeed \(Q=0\) in the coefficient
field and \(\partial_XT=T^2\). We will bound these two derivatives
using different coefficient extensions.

\paragraph{From a cyclic frame to quadratic equations.}
The first-column recursion \eqref{eq:geo-small-column} for
\((v_i,T^Q z_i)^\top\) reduces to the following equations for
\(u_i=\bar v_i\) and \(\bar z_i\):
\[
   u_{i+1}=(1+d_{i+1}y)u_i^D,\qquad \bar z_{i+1}=d_{i+1}y u_i^D .
\]
One circuit has the form \(u_0=c_*u_0^{D^s}\) with
\(c_*\in k(y)^\times\). The exponent \(D^s-1\) is odd, so we can
choose a nonzero cyclic solution in a finite separable extension
\(k_*/k(y)\). Inside a common algebraic closure of \(K_b\), put
\[
       K_1=k_*((T)),\qquad \widehat L_1=\widehat L K_1 .
\]
Iteration starting from the constant lifts gives the first column
in \(K_1\), since each application multiplies the valuation of
differences by at least \(D\). In fact
\[
 \frac{P^D+P}{T^Q}=y+T^{Q(D-1)}y^D,\qquad (T^Q)^{D-1}=T^{Q(D-1)} .
\]
The first error and hence all subsequent errors have order at least
\(Q(D-1)\), so \(v_i-u_i\in T^{Q(D-1)}k_*[[T]]\).
As in Section~\ref{sec:geo-integrality}, any cyclic first column
differs from the original frame by cyclic constant coordinates
\(r_i\in\mathbb F_{D^s}^2\): writing it as \(g_i r_i\) gives
\(r_{i+1}=r_i^{[D]}\). Complete \(r_0\) to a determinant-one
matrix over \(\mathbb F_{D^s}\) and propagate it by these powers.
Thus we have chosen a second column without changing the field
generated by the frame.

Write the second column as
\((0,1/v_i)^\top+\lambda_i(v_i,T^Qz_i)^\top\).
Substitution in \eqref{eq:geo-2.1} gives
\[
 \lambda_{i+1}+\lambda_i^D=T^{-Q}f_i+\epsilon_i,\qquad
 f_i=\frac{d_{i+1}y}{u_i^Du_{i+1}}\in k_*,
 \qquad \epsilon_i\in T^{Q(D-2)}k_*[[T]] .
\]
Here \(Q(D-2)>0\). The cyclic system
\(\eta_{i+1}+\eta_i^D=\epsilon_i\) is solvable in
\(T k_*[[T]]\) by contraction. This elimination takes place in
\(K_1=k_*((T))\), not necessarily in \(K_b=k(y)((T))\):
the coefficients of the lifted column need not belong to \(k(y)\).
Replacing \(\lambda_i\) by
\(\lambda_i+\eta_i\) therefore removes the errors exactly and
does not change the generated field over \(K_1=k_*((T))\).
All frame entries are recovered from \(K_1\) and the adjusted
\(\lambda_i\), and all these scalars from \(\lambda_0\) by the
recursion. Since a finite extension of \(K_1\) is complete,
\(\widehat L_1=K_1(\lambda_0)\).

Put \(q_*=D^s=2^{f_{\rm tr}}\). One circuit of the adjusted recursion gives
\[
 \lambda_0^{q_*}+\lambda_0
    =\Xi:=\sum_{i=0}^{s-1}(T^{-Q}f_i)^{D^{s-1-i}} .
\]
For \(\theta\in\mathbb F_{q_*}\), set
\(p_\theta(Z)=\sum_{r=0}^{f_{\rm tr}-1}(\theta Z)^{2^r}\) and
\(w_\theta=p_\theta(\lambda_0)\). Telescoping gives
\(w_\theta^2+w_\theta=\theta\Xi\). Choose trace-dual bases
\((\theta_r)\), \((\theta_r^\vee)\) of \(\mathbb F_{q_*}\) over
\(\mathbb F_2\). Then
\[
  \sum_{r=1}^{f_{\rm tr}}\theta_r^\vee p_{\theta_r}(Z)=Z
  \quad\text{as polynomials}.
\]
For \(Z\in\mathbb F_{q_*}\) this is trace duality, and the degree
is less than \(q_*\). Evaluating at \(\lambda_0\) shows that the
\(w_{\theta_r}\) generate \(\widehat L_1\) over \(K_1\).

The powers in \(\Xi\) must still be removed before estimating
derivatives. Write \(\wp(x)=x^2+x\). For \(x\in K_1\),
\(x^{2^n}+x=\wp(\sum_{r=0}^{n-1}x^{2^r})\). Thus
\[
 \theta x^{2^n}=(\theta^{1/2^n}x)^{2^n}
       \equiv \theta^{1/2^n}x \pmod{\wp(K_1)} .
\]
Only the finite-field scalar \(\theta\) needs roots. In particular
\[
 \theta\Xi\equiv T^{-Q}F_\theta\pmod{\wp(K_1)},\qquad
 F_\theta=\sum_{i=0}^{s-1}\theta^{1/D^{s-1-i}}f_i\in k_* .
\]
A difference in \(\wp(K_1)\) amounts to translating a root by an
element of \(K_1=k_*((T))\). We obtain
\[
 \widehat L_1=K_1(z_1,\ldots,z_{f_{\rm tr}}),\qquad
             z_r^2+z_r=T^{-Q}F_{\theta_r}.
\]

\begin{lemma}[Derivative loss in a tower of quadratic extensions]
\label{lem:geo-derivative}
Let \(M_0\) be a complete discretely valued field of characteristic
two, and \(\partial\) a derivation with
\(v(\partial x)\ge v(x)\) for every \(x\in M_0\). Suppose
\(v(a_r),v(\partial a_r)\ge -L\), \(L\ge0\), for each right side
of a finite list of equations \(z_r^2+z_r=a_r\) over \(M_0\).
On \(M=M_0(z_1,\ldots,z_b)\), use the unique extensions of the
valuation and the derivation. Then
\[
                v(\partial x)\ge v(x)-L\qquad (x\in M^\times).
\]
Here the valuation keeps the scale of the initial field.
\end{lemma}

\begin{proof}
The valuation extends uniquely by completeness, and the derivation
by separability. Set \(v(0)=+\infty\). Say that the loss on a field
\(M_j\) is at most \(\ell\) if
\(v(\partial x)\ge v(x)-\ell\) for every nonzero \(x\in M_j\).
Maintain the following bounds in the current field:
\[
  0\le h\le L,\qquad v(a)\ge-h,\qquad v(\partial a)\ge-L,
   \qquad \text{loss on } M_j\ \le L-h/2,
\]
where \(a\) ranges over the remaining right sides. They hold initially
with \(h=L\). Throughout, a pole order is measured on the initial
scale; divisibility by two is tested in the \emph{current} value group.

\emph{Reduction.} If \(a\) has pole order \(p>0\) with
\(p/2\in v(M_j^\times)\), choose \(t\in M_j\) with \(v(t)=p/2\).
When \(\overline{t^2a}\) is a square in the residue field, lift a
square root to a unit \(b\) and put \(w=b/t\). Replace \(a\) by
\(a+w^2+w\), translating the root by \(w\). The leading terms
of \(a\) and \(w^2\) cancel, and \(w\) has smaller pole order,
so the pole order strictly decreases. In characteristic two
\(\partial(w^2+w)=\partial w\), and
\[
 v(\partial w)\ \ge\ -p/2-(L-h/2)\ \ge\ -L.
\]
Thus all bounds persist. Discreteness of the value group makes each
sequence of reductions finite. Reduce all remaining equations.

\emph{No remaining poles.} Each polynomial \(Z^2+Z+a\) now has
separable reduction. If its reduction has a root in the current
residue field, Hensel lifting gives both roots in \(M_j\). Otherwise
the residue of a root \(z\) has degree two, and
\(v(u+wz)=\min\{v(u),v(w)\}\) for \(u,w\in M_j\).
Writing \(\ell=L-h/2\), we have
\(v(\partial z)=v(\partial a)\ge v(a)-\ell\ge-\ell\).
Differentiating \(u+wz\) shows that the loss is still at most
\(\ell\). Continue through the remaining integral equations.

\emph{A pole remains.} Choose an equation whose right side \(a\)
has maximal pole order \(\widetilde h>0\), and adjoin a root \(z\).
Then \(v(z)=-\widetilde h/2\) and, for \(u,w\in M_j\),
\[
             v(u+wz)=\min\{v(u),v(w)-\widetilde h/2\}.
\]
Indeed, if \(\widetilde h/2\notin v(M_j^\times)\), the two terms
have values in distinct cosets whenever both are nonzero.
Otherwise take \(t\in M_j\) of value \(\widetilde h/2\).
The unit \(\zeta=tz\) satisfies \(\zeta^2+t\zeta=t^2a\).
By reduction, \(\overline{t^2a}\) is not a square, so
\(1,\bar\zeta\) are linearly independent over the residue field
of \(M_j\). This precludes cancellation also in the second case,
even when the residue extension is inseparable.

With \(\ell=L-h/2\), the three terms of
\(\partial(u+wz)=\partial u+(\partial w)z+w\partial a\)
have valuations bounded below by
\[
 v(u)-\ell,\qquad v(w)-\widetilde h/2-\ell,\qquad v(w)-L,
\]
respectively. The minimum formula gives a loss of at most
\(\max\{\ell,L-\widetilde h/2\}=L-\widetilde h/2\).
Thus the invariant holds with \(h\) replaced by \(\widetilde h\).
The number of unprocessed equations has decreased, and we repeat
the reduction in the new field. At termination the loss is at most
\(L\), as claimed.
\end{proof}

\paragraph{Applying the derivative bounds.}
First take \(M_0=K_1\) and extend \(d/dy\) from \(k(y)\)
to \(k_*\) by separability. Acting coefficientwise on \(K_1\), this
derivation \(\partial_y\) preserves the valuation filtration.
The right sides \(T^{-Q}F_{\theta_r}\) and their derivatives have
pole orders at most \(Q\), so Lemma~\ref{lem:geo-derivative} gives
\(v(\partial_y x)\ge v(x)-Q\) on \(\widehat L_1\). On \(L_Z\)
this derivation equals \(T^Q\partial_P\): the two agree on \(k(T,y)\)
and \(L_Z/k(T,y)\) is finite separable. For \(f\in\mathcal O_v\)
it follows that \(v(\partial_P f)\ge-2Q\), so \eqref{eq:geo-4.3}
gives \(v(\gamma_X)\le Q\) in the normalization \(v(T)=1\).

For the bound on \(\partial_X\), take \(K_2=k_*^{1/Q}((T))\) and the
compositum \(\widehat L_2=\widehat L_1K_2\) in a common valued
overfield. Use \(T\partial_T\), which annihilates this enlarged
coefficient field and preserves the valuation filtration of \(K_2\).
We cannot make this purely inseparable enlargement for \(\partial_y\):
an extension of that derivation would give both
\(\partial_y y=1\) and \(\partial_y((y^{1/Q})^Q)=0\).
Over \(K_2\) the same quadratic extensions
are generated using
\[
       T^{-Q}F_{\theta_r}
        =\bigl(T^{-1}F_{\theta_r}^{1/Q}\bigr)^Q
        \equiv T^{-1}F_{\theta_r}^{1/Q}\pmod{\wp(K_2)} .
\]
The latter right sides and their \(T\partial_T\) derivatives have
pole orders at most one. Lemma~\ref{lem:geo-derivative} on
\(\widehat L_2/K_2\) gives \(v(T\partial_T x)\ge v(x)-1\).
Thus \(T^2\partial_T\) preserves integrality. Its restriction to
\(L_Z\) equals \(\partial_X\), again by separability over \(k(T,y)\).
The second formula in \eqref{eq:geo-4.3} now gives \(v(\gamma_P)\le0\).

At the vertical ends the constant diagonal change in
Section~\ref{sec:geo-integrality} exchanges the roles of the axes,
with the \(c_i\) in place of the \(d_i\). Hence the normalized
coefficients of \((\gamma_X,\gamma_P)\) are bounded componentwise by
\((Q,0)\) above \(E_Q^H\) and by \((0,Q)\) above \(E_Q^V\).

Combining \eqref{eq:geo-3.4} with the \(D\) horizontal ends and
the above base intersections yields
\begin{equation}\label{eq:geo-4.4}
 \begin{aligned}
 \widehat Y_P\gamma_X
    &\le -QN+\frac{DQN}{D-1}=\frac{QN}{D-1},\\
 \tfrac12\widehat Y_P^2-\widehat Y_P\gamma_X
    &\ge -\frac{QN}{2(D-1)} .
 \end{aligned}
\end{equation}
The analogous estimate holds for \(\widehat Y_X\gamma_P\).
Also \(\widehat Y_X Z'_0\ge0\), since \(Z'_0\) is effective on the
omitted boundary, \(A_H Z'_0=0\), and the base representative
of \(\widehat Y_X-A_H\) there has only nonnegative intersections.

\subsection{Local coordinates beyond the middle exceptional curve}
\label{sec:geo-outer}

To recover the loss in \eqref{eq:geo-4.4} we need two different
pieces of local information. Integrality of the new translates
requires a divisibility statement for \emph{every} divisorial
valuation, even one centered at a closed point of the blown-up
base. Computing the intersections requires exact differential
orders only at the generic points of a finite list of rays.

Work at a horizontal end \(X=\infty,P=P_0\); the diagonal
change of basis in Section~\ref{sec:geo-integrality} treats a vertical
end after exchanging the two axes. Put
\[
  T=1/X,\qquad y=(P-P_0)T^{-Q},\qquad
  A=v(T)>0,\qquad 0<\delta=v(y)\le QA.
\]
Use the integer normalization of a discrete valuation of the covering
function field. In the completed branch let \(K_v\) denote the
closure of \(k(T,y)\). Unlike the preceding calculation at
\(\delta=0\), here \(y\) has strictly positive value and we need
no extension of the residue field to construct the first column.
The \(j\)-th critical ray means the monomial valuation on the base
with \(\delta/A=Q/j\). We will determine the orders on every branch
above that ray.

\subsubsection{Reducing the cyclic equations to additive equations}

Write \(m=T^Q\) locally, and let
\(y_*=(P^D+P)/m=y+T^{Q(D-1)}y^D\).
The first column \((v_i,m z_i)^\top\) solves
\[
 \begin{aligned}
 v_{i+1}&=(1+d_{i+1}y_*)v_i^D+d_{i+1}y_*m^{D-1}z_i^D,\\
 z_{i+1}&=d_{i+1}y_*v_i^D+(1+d_{i+1}y_*)m^{D-1}z_i^D .
 \end{aligned}
\]
In this sector the terms involving \(y_*\) vanish on reduction,
so the cyclic equations have a particularly simple starting point.
The residue solution \(v_i=1,z_i=0\) lifts in \(K_v\),
since iteration multiplies the valuation of differences by
at least \(D\). Using \(d_i^D=d_{i+1}\) and iterating the first
equation modulo elements of valuation at least \(Q(D-1)A\) gives
\[
                v_i\equiv\prod_{a\ge0}(1+d_i y^{D^a}).
\]

The product converges since \(\delta>0\). For the second column
\((0,1/v_i)^\top+\lambda_i(v_i,mz_i)^\top\), equation
\eqref{eq:geo-2.1} now reads, modulo terms of positive valuation,
\[
 \lambda_{i+1}+\lambda_i^D
  =\frac{d_{i+1}T^{-Q} y_*}{v_i^D v_{i+1}}
  \equiv T^{-Q}\sum_{r\ge1}d_{i+1}^r F_r(y),
\]
where the formal series are defined by
\[
  \sum_{r\ge1}Z^r F_r(Y)
     =\frac{ZY}{(1+ZY)\prod_{a\ge1}(1+ZY^{D^a})^2}.
\]
In fact the two products in the denominator of the preceding
congruence agree from the factor of degree \(D\) onward, and the
error has valuation at least \(Q(D-2)A>0\).

Each \(F_r(Y)\) starts with \(Y^r\): using any factor with
\(Y\)-degree at least \(D\) in the denominator expansion raises the
\(Y\)-degree strictly above the \(Z\)-degree. Terms of positive
valuation can again be removed by solving the corresponding cyclic
recursion in \(K_v\). The first column is a constant linear combination
of the columns of the original solution; it extends to a determinant-one
frame by a constant choice of second column. In particular we may take
all the \(\lambda_i\) in the given branch, and conversely these elements
and \(K_v\) generate the branch.

For \(\delta\ge QA/s\) retain only \(1\le r\le s\), since the
remaining summands have positive valuation. For \(\delta<QA/s\)
express each vector \((d_i^r)_i\), \(r>s\), in the basis formed by
the first \(s\) such vectors. This basis exists by the Vandermonde
determinant, since the \(d_i\) are distinct and nonzero. Add the
corresponding linear combinations of \(F_r\) to \(F_1,\ldots,F_s\)
and denote the resulting series by \(G_1,\ldots,G_s\). In the
truncated case set \(G_r=F_r\). Only finitely many summands
contribute to each coefficient, and
\(G_r(Y)=Y^r+O(Y^{r+1})\) in both cases. Continue to write
\(\lambda_i\) for the adjusted generators after subtracting the
positive-valuation corrections in \(K_v\). These translations do
not change the generated field over \(K_v\). Change coordinates
by the same Vandermonde matrix:
\begin{equation}\label{eq:geo-5.1}
  \lambda_i=\sum_{r=1}^s d_i^r u_r,\qquad
  u_r^D+u_r=T^{-Q}G_r(y)\quad(1\le r\le s).
\end{equation}
Indeed, substitution into the cyclic system gives the latter
equations after multiplication by the inverse of \((d_{i+1}^r)_{i,r}\).
At a critical ray with \(j\le s\), the equations for \(r>j\)
have positive-valuation right sides, so their roots lie in \(K_v\):
one root is obtained by iteration and all others
differ by constants in \(\mathbb F_D\).

\subsubsection{An invertible reduction by one equation}

Consider a system of the form \eqref{eq:geo-5.1} with any number
of equations and constant-coefficient series of the prescribed
leading orders. Replacing \(y\) by \(G_1(y)\) and composing the
other series with the inverse series makes \(G_1(Y)=Y\). It preserves
the leading terms and changes the differential of \(y\) only by a unit.
Whenever \(\delta<QA\), set \(T'=1/u_1\) and \(y'=Tu_1^Q\). The
first equation and the valuation of its right side give
\begin{equation}\label{eq:geo-5.2}
 \begin{aligned}
 T&=y'T'^Q, & y&=y'^Q(1+T'^{D-1}),\\
 A'&=v(T')=(QA-\delta)/D, & \delta'&=v(y')=\delta/Q .
 \end{aligned}
\end{equation}
Both new parameters have positive value.

For \(r\ge2\), let \(g_r\) be obtained from \(G_r\) by taking
\(Q\)-th roots of the coefficients, leaving the exponents unchanged.
Set
\[
 b_r=T'^{-Q}g_r(y')/y',\qquad C_r=G'_r(y'^Q).
\]
Taylor expansion in \(T'^{D-1}\), using
\(T^{-Q}=y'^{-Q}T'^{-D}\), gives
\[
       T^{-Q}G_r(y)= b_r^Q+T'^{-1} C_r+\eta_r,\qquad v(\eta_r)>0.
\]
The terms of order at least two contain \(T'^{D-2}\) and no
negative powers of \(y'\) after division by \(y'^Q\). The term
of order one, in contrast, need not be integral. Remove only
\(\eta_r\) by adding a positive-valuation solution of
\(w^D+w=\eta_r\) from the closure of \(k(T',y')\), namely
\(w=\sum_{a\ge0}\eta_r^{D^a}\).
Still writing \(u_r\) for the adjusted root, use the change and its
inverse
\[
        u'_{r-1}=u_r^Q+b_r,\qquad
        u_r=(u'_{r-1})^Q+T'^{-1} C_r .
\]
Indeed, \((u'_{r-1})^Q=u_r^D+b_r^Q=u_r+T'^{-1}C_r\).
Raising this identity to the \(Q\)-th power and adding
\(u'_{r-1}\) yields
\begin{equation}\label{eq:geo-5.3}
 (u'_{r-1})^D+u'_{r-1}
      =T'^{-Q}\bigl(g_r(y')/y'+G'_r(y'^Q)^Q\bigr).
\end{equation}
The first term in parentheses starts with \(y'^{r-1}\), while
the second has order at least \(D(r-1)>r-1\).
We have recovered the same type of system with one fewer equation.
The transformation requires roots of constants only, not purely
inseparable roots of arbitrary elements of the branch.

At any integral valuation we can iterate until either the equations
run out or \(\delta_i\ge QA_i\) in the current coordinates.
Starting with \(T_0=T\), equation~\eqref{eq:geo-5.2} shows inductively
that \(\delta_i=\delta/Q^i\), and that the following numbers are integers:
\begin{equation}\label{eq:geo-5.4}
          m_i=\frac{(QA-i\delta)_+}{Q^{i+1}}\in\mathbb Z,
          \qquad 1\le i\le s.
\end{equation}
Indeed, when the numerator is positive the preceding step exists:
\(\delta_{i-1}<QA_{i-1}\) is exactly \(i\delta<QA\).
Substituting \(A_{i-1}=(QA-(i-1)\delta)/Q^i\) and
\(\delta_{i-1}=\delta/Q^{i-1}\) into \eqref{eq:geo-5.2} gives
\(m_i=v(T_i)\), an integer in the original branch. Once
\(i\delta\ge QA\) the formula gives zero without requiring any
further parameters. No monomial assumption was used here.

\subsubsection{The complete field over a critical ray}

\begin{lemma}[Completion on each critical ray]\label{lem:critical-field}
Let \(1\le j\le s\), \(g_*=\gcd(j,Q)\), and let \(E\) be
\emph{any} prime divisor above the generic point of the ray
\(\delta/A=Q/j\). In the integer normalization of its branch,
the last parameter \(\tau=T_{j-1}\) and the last root \(z\) below
give the completed field \(k(z)((\tau))\). In particular \(\tau\)
is a uniformizer, the residue field is \(k(\bar z)\), and the
ramification index and residue degree are respectively
\(g_*Q^{j-1}\) and \(DQ^{j-1}/g_*\).
\end{lemma}

\begin{proof}
Fix one such \(E\) and write \(\widehat L\) for the corresponding
completion. The primitive base vector in
\((T,y)\) is \((j/g_*,Q/g_*)\), and the base residue field is
\(k(\rho)\), where
\(\rho=\overline{y^{j/g_*}/T^{Q/g_*}}\)
is transcendental over \(k\). Indeed, this zero-weight monomial
and a weight-one Laurent monomial obtained by B\'ezout give
unimodular coordinates on the torus. Thus the residue of
\(y^j/T^Q\) is \(\rho^{g_*}\).
By \eqref{eq:geo-5.1} only the first \(j\) equations are needed.
After \(j-1\) reductions and a final normalization of the first
series, the last root \(z\) satisfies
\[
              z^D+z=y_{j-1}/T_{j-1}^Q .
\]
The right side has value zero and transcendental residue. In detail,
the change of leading monomials in \eqref{eq:geo-5.2} gives
\[
  (-Q,j)\begin{pmatrix}Q&1\\0&Q\end{pmatrix}^{j-1}
       =(-Q^j,Q^{j-1}).
\]
Each series normalization has leading coefficient one. Thus the
residue of \(y^j/T^Q\) is
\((\bar z^D+\bar z)^{Q^{j-1}}\), and \(\bar z\) is transcendental.

We claim that the entire completed branch is
\(k(z)((T_{j-1}))\). This is a closed subfield of the branch:
nonzero elements of \(k(z)\) are units whose residues give an
isomorphic copy of \(k(\bar z)\), and a series in the positive-value
element \(T_{j-1}\) converges with the order of its first term.

For the reverse inclusion, write \(M=k(z)((T_{j-1}))\).
At level \(i\), denote the parameter before normalization by
\(\widetilde y_i\) and the normalized one by
\(y_i=\phi_i(\widetilde y_i)\), where \(\phi_i\) is the first
series of that level. Denote the \(j-i\) roots at entry to the
level by \(u_{i,r}\), before removal of any Taylor remainders at
that level. Normalizing the parameter changes only the series
on the right of the equations, not the roots. All the \(\phi_i\)
and their formal inverses have coefficients in \(k\) and linear
term \(Y\), so they converge on elements of positive valuation.

The descending induction asserts that \(M\) contains \(T_i,y_i\)
and every unadjusted root \(u_{i,r}\) at entry to level \(i\).
We track valuations in \(\widehat L\), without assuming that
\(\tau\) is a uniformizer. The forward recurrence gives
\[
  \delta_i=\delta/Q^i>0,\qquad
  A_i=(QA-i\delta)/Q^{i+1}>0 \qquad(0\le i<j).
\]
Here positivity follows from \(j\delta=QA\). These valuations
are integers on the chosen branch. A power series over \(k\)
evaluated at \(y_i\) has its terms of degree at least \(m\) in
valuation at least \(m\delta_i\). Thus every inverse normalization
converges inside the closed subfield as soon as its argument is in
\(M\), and preserves its positive valuation.

At the last level we know \(T_{j-1}\), \(u_{j-1,1}=z\), and
\(y_{j-1}=T_{j-1}^Q(z^D+z)\) in \(M\). Suppose the assertion holds
at level \(i+1\). For \(i=j-2,j-3,\ldots,0\), proceed in this order:
\begin{enumerate}

\item Undo the normalization at level \(i+1\). The primed
parameters in \eqref{eq:geo-5.2} are \(T'=T_{i+1}\) and
\(y'=\phi_{i+1}^{-1}(y_{i+1})\), not the normalized \(y_{i+1}\).
Thus the preceding parameters and first root in \(M\) are
\[
 T_i=y'T'^Q,\qquad y_i=y'^Q(1+T'^{D-1}),\qquad u_{i,1}=1/T'.
\]

\item For each \(2\le r\le j-i\), use the normalized level-\(i\)
series \(G_r\) and the primed parameters just recovered to evaluate
\(b_r,C_r\) as in the reduction. The Taylor remainder is now
known without knowing \(u_{i,r}\):
\[
 \eta_r=T_i^{-Q}G_r(y_i)-b_r^Q-T'^{-1}C_r .
\]
More explicitly, a monomial of degree \(m\ge r\) in \(G_r\)
contributes at Taylor order \(h\ge2\) a scalar multiple of
\(y'^{Q(m-1)}T'^{h(D-1)-D}\). Hence at every inverse step
\[
 v(\eta_r)\ge Q(r-1)\delta_{i+1}+(D-2)A_{i+1}>0.
\]
The bound also applies to the infinite series since the first
term grows with \(m\) before taking the minimum. Thus
\(w_r=\sum_{a\ge0}\eta_r^{D^a}\) converges in \(M\). It is the
unique positive-valuation solution used in the forward step, since
two different solutions differ by a nonzero constant in \(\mathbb F_D\).

\item The root called \(u'_{r-1}\) in \eqref{eq:geo-5.3} is
\(u_{i+1,r-1}\). The inverse formula first recovers the adjusted
root, then adding \(w_r\) undoes the adjustment in characteristic
two. Thus for each \(2\le r\le j-i\),
\[
 u_{i,r}=\bigl(u_{i+1,r-1}\bigr)^Q+T'^{-1}C_r+w_r\ \in M .
\]
\end{enumerate}

Finally \(T=T_0\) and \(y=\phi_0^{-1}(y_0)\) lie in \(M\),
as do the first \(j\) roots of the original system. For \(j=1\)
this final normalization reversal is the only one needed.

By closedness \(K_v\subseteq M\), so the remaining roots, already
in \(K_v\), belong to \(M\) as well. The Vandermonde change in
\eqref{eq:geo-5.1} recovers the adjusted \(\lambda_i\); undoing
their translations in \(K_v\) recovers the original second column.
The first column is in \(K_v\) and the change of frame is constant.
Hence \(M\) contains the entire completed branch.
Thus \(T_{j-1}\) is a uniformizer and \(\bar z\) a separating
residue parameter.
Using \(A_{j-1}=1\), \(\delta_{j-1}=Q\) and working backwards gives
the integer normalization
\begin{equation}\label{eq:geo-5.5}
       A_i=(j-i)Q^{j-1-i},\qquad \delta_i=Q^{j-i},
       \qquad 0\le i\le j-1.
\end{equation}
In particular \(v(T)=jQ^{j-1}\). Relative to the primitive base
valuation, the ramification index is \(e_E=g_*Q^{j-1}\).
The formula for the residue of \(y^j/T^Q\) gives
\[
        \rho=(\bar z^D+\bar z)^{Q^{j-1}/g_*}.
\]
Here \(g_*\) is a power of two dividing \(Q^{j-1}\) (for \(j=1\)
it equals one), so taking the \(g_*\)-th root is unambiguous.
The residue degree, including any inseparable part, is
\(f_E=DQ^{j-1}/g_*\). Indeed, the degree of \(k(\bar z)\)
over \(k(\rho)\) is the degree of this polynomial in \(\bar z\):
subtracting an independent indeterminate from a nonconstant
polynomial gives an irreducible polynomial over the rational
function field of that indeterminate, by primitivity and linearity
in the indeterminate. Thus \(e_E f_E=D^j\).
\end{proof}

\paragraph{An independent degree check.}
One can exclude an extra residue extension or ramification without
using the inverse induction. The first \(j\) additive equations
generate the branch over \(K_v\), so its degree is at most \(D^j\).
Put \(m=v_E(\tau)\ge1\) before identifying the completed field.
The forward valuation recurrence gives \(v_E(T)=jQ^{j-1}m\);
thus \(e_E=g_*Q^{j-1}m\). The leading-monomial calculation
already embeds \(k(\bar z)\) into the residue field, so
\(f_E\ge DQ^{j-1}/g_*\). Consequently
\[
  mD^j\le e_E f_E\le [\widehat L:K_v]\le D^j .
\]
For the middle inequality, lift a residue-field basis to units and
multiply by representatives of the value-group cosets. These products
are independent over \(K_v\): terms from different cosets cannot
cancel at the least valuation, and within one coset cancellation
would contradict residue independence. Thus \(m=1\) and the residue
field is exactly \(k(\bar z)\). Repeatedly lifting the leading
residue in \(k(z)\) and subtracting the corresponding power of
\(\tau\) recovers the Laurent expansion by completeness.

\subsubsection{Transversality and the two differential orders}

One may measure differential orders in the basis \(d\tau,dz\),
where \(\tau=T_{j-1}\). The square subfield of the completion is
\(k(z^2)((\tau^2))\), and the two derivatives are given by
termwise differentiation. To compare with the regular differential
basis at the prime divisor of \(Z\), write a uniformizer \(\pi\)
and a lift \(w\) of a separating residue parameter in that local
ring as
\[
       \pi=c_1(z)\tau+O(\tau^2),\qquad
       w=c_0(z)+O(\tau).
\]
Here \(c_1\ne0\) and \(c'_0\ne0\), the latter because the residue
parameter separates \(k(\bar z)\) over \(k\). The matrix of
\((d\pi,dw)\) in \((d\tau,dz)\) is triangular modulo \(\tau\)
with diagonal \(c_1,c'_0\). Its determinant is a unit, so this
calculation preserves orders of both one-forms and two-forms.
The series substitutions are legitimate under differentiation,
which loses at most one order in these coordinates.

Let \(y_i\) denote the normalized parameter at each stage.
Differentiating \eqref{eq:geo-5.2} gives, up to unit factors coming
from the series changes,
\[
 dT_i=T_{i+1}^Q\,dy_{i+1},\qquad
 dy_i=y_{i+1}^Q T_{i+1}^{D-2}\,dT_{i+1}.
\]

At the last stage \(dy_{j-1}=T_{j-1}^Q dz\).
The recurrence interchanges the two differential directions at
each step. In particular neither acquires a component in the other
direction. The two differentials remain on distinct basis vectors, so their
wedge has order equal to the sum of their orders. Since
\(dX=T^{-2}dT\) and \(dP=T^Qdy\), \eqref{eq:geo-3.6} implies
\begin{equation}\label{eq:geo-5.6}
       v(K_Z)=2v(B_X)+2v(B_P),\qquad v(Z'_0)=0
\end{equation}
above the generic points of all critical rays. We do not need
this assertion over their closed points.

Put \(H_i^*=\tfrac12v(T_i^Qdy_i)\) and
\(V_i^*=\tfrac12v(T_i^{-2}dT_i)\). Their terminal values are
\(Q,-1\). The differential formulas and
\(QA_i=\delta_i+DA_{i+1}\) give
\[
 H_i^*=QA_i+V_{i+1}^*,\qquad V_i^*=H_{i+1}^*-A_i .
\]
Writing \(U_i^*=H_i^*-QA_i\), we have \(U_{j-1}^*=0\),
\(U_i^*=V_{i+1}^*\) and, by \eqref{eq:geo-5.5},
\(V_i^*=U_{i+1}^*-Q^{j-1-i}\). Thus the subtractions in \(U_0^*\)
occur at the odd indices and those in \(V_0^*\) at the even
indices, including the terminal subtraction when appropriate.
At a horizontal end the coefficient of \(\gamma_X\) is \(H_0^*\);
at a vertical end it is \(V_0^*\) in the exchanged coordinates.
Dividing by \(A_0=jQ^{j-1}\) gives
\begin{equation}\label{eq:geo-5.7}
 \begin{aligned}
   \gamma_j^H&=Q-\frac1j\sum_{\substack{1\le i<j\\i\ \mathrm{odd}}}Q^{-i},\\
   \gamma_j^V&=-\frac1j\sum_{\substack{0\le i<j\\i\ \mathrm{even}}}Q^{-i}.
 \end{aligned}
\end{equation}
For instance \(\gamma_1^H=Q\) and \(\gamma_1^V=-1\).
The normalization here is \(v(T)=1\) on the relevant side, not
necessarily the primitive base valuation. As a check at \(j=2\),
\(v(T)=2Q\), \(v(dX)=-2Q\), and \(v(dP)=4D-2\). Thus the two
normalized orders are \(Q-1/(2Q)\) and \(-1/2\), respectively
for the horizontal and exchanged vertical calculation.

\paragraph{Uniformity over the branches.}
Lemma~\ref{lem:critical-field} started with an arbitrary branch.
In the positive-slope calculation the first column lifts the same
residue solution \((1,0)\) over the base completion on every branch.
Completing that column to a frame uses only a constant matrix.
Different roots of each additive equation differ by constants;
the leading coefficients of the normalizing series are one.
In every case the last residue is transcendental, the two
differentials have independent initial directions, and their
orders are determined by \eqref{eq:geo-5.5} and the same terminal
values \(Q,-1\). Thus \eqref{eq:geo-5.7} holds with equality on
each branch, independently of the frame.

At slope zero we use only a common upper bound, not equality
between branches. For each completed branch one may form its own
compositum with \(K_1\) or \(K_2\) as in the two applications of
Lemma~\ref{lem:geo-derivative}. The bounds on the additive
right sides depend only on \(v(T)=1\) and the coefficient-field
derivation. Their restrictions agree with the specified derivations
on the original branch function field by separability. The resulting
bounds \((Q,0)\) and \((0,Q)\) therefore hold on every branch on
the respective sides, which suffices with the nonnegative endpoint
weights below.

\subsection{Integral piecewise-linear corrections and their intersections}
\label{sec:geo-correction}

\subsubsection{Selecting the breakpoints}

Use \(\xi=\delta/A\) at each end, so \(\xi=l/A-Q\) in horizontal
coordinates. The ray \(\xi=0\) corresponds to the \(Q\)-th
exceptional curve, and \(\xi=Q\) to the last chart. Take a smooth
subdivision containing the rays \(\xi_j=Q/j\) for \(1\le j\le s\).
Such a subdivision requires only finitely many blowups: a blowup at
the intersection of adjacent components inserts the sum of their
primitive vectors, and the Euclidean algorithm reaches any given
rational ray. None of the added blowups meets the grid in the last
chart.

For \(1\le i<s\) define the following function on \([0,Q]\) and
extend it by zero outside that interval:
\[
 f_i(\xi)=\frac{(Q-i\xi)_+-(Q-(i+1)\xi)_+}{Q^{i+1}}
         =Q^{-i-1}\min\{\xi,(Q-i\xi)_+\}.
\]
Assign the coefficient \(a_*f_i(\xi_*)\) to the base curve
corresponding to a primitive vector \((a_*,b_*)\) in the coordinates
\((T,y)\), where \(\xi_*=b_*/a_*\) and \(a_*=\operatorname{ord}_{C_*}T\).
The grid line itself has coefficient zero. Summing over the \(D\)
horizontal ends and pulling back to \(Z\) gives a divisor \(F_i^H\);
define \(F_i^V\) in the same way at the vertical ends.

At each prime divisor above the interval the coefficient of the
pullback is \(A f_i(\xi)\). Indeed the homogeneous function in
\((A,\delta)\) is linear on each cone of the subdivision, where
a local equation of a multiple of the divisor is a monomial times
a unit. At \(\xi=0\) the coefficient is zero directly from
\(f_i(0)=0\); the positive-valuation calculation does not apply
there. For \(0<\xi\le Q\), \eqref{eq:geo-5.4} gives
\[
                     A f_i(\xi)=m_i-Qm_{i+1}\in\mathbb Z .
\]
This proves integrality even for valuations with \(\xi<Q/s\) and for
curves of the resolution mapping to points. Checking integrality at
the breakpoints alone would not have sufficed. Both pullbacks
restrict to zero on \(U\).

\subsubsection{Orthogonality and the sign at the endpoint}

Write \(D_f\) for the base divisor of one such function at one end.
For a ray \(C_*\) one has
\[
  D_f C_*=\frac{f'(\xi_*+)-f'(\xi_*-)}{a_*}.
\]
In fact the divisor of \(T\) has zero intersection with \(C_*\).
Subtracting \(f(\xi_*)\operatorname{div}T\) locally removes the
coefficient of \(C_*\). Each neighbor then contributes
\(a_\pm(f(\xi_\pm)-f(\xi_*))\); the adjacent primitive determinants
are one in absolute value, so that
\(a_\pm(\xi_\pm-\xi_*)=\pm1/a_*\). At the final ray the right
neighbor is the strict grid line, with both its coefficient and the
outgoing slope taken as zero. Consequently the intersection of two
such divisors is \(-\int f'g'\,d\xi\), by summing the slope jumps
against the values of the other function.

For \(i<j\), the derivative \(f_i'\) is constant almost everywhere
on the support of \(f_j\), and the integral therefore vanishes.
Different ends are disjoint. The nonzero derivatives of \(f_i\)
are \(Q^{-i-1}\) and \(-iQ^{-i-1}\) on intervals of respective
lengths \(Q/(i+1)\) and \(Q/(i(i+1))\).
Multiplying \(-\int(f_i')^2\,d\xi\) by the number of ends and the
degree of the cover gives
\begin{equation}\label{eq:geo-6.1}
 (F_i^H)^2=(F_i^V)^2
    =-DN Q^{-2i-2}\left(\frac{Q}{i+1}+\frac{iQ}{i+1}\right)
    =-NQ^{1-2i}.
\end{equation}
All these divisors are orthogonal to \(Y_P,Y_X,W_P,W_X\):
total fibers have zero intersection with exceptional curves,
the strict grid does not meet the support of the corrections, and
the inner corrections have nonzero base intersections only where
the piecewise-linear coefficients vanish.

Now take
\begin{equation}\label{eq:geo-6.2}
 \begin{aligned}
 Z_P&=\widehat Y_P
       -\sum_{\substack{1\le i<s\\i\ \mathrm{odd}}} F_i^H
       -\sum_{\substack{1\le i<s\\i\ \mathrm{even}}} F_i^V,\\
 Z_X&=\widehat Y_X
       -\sum_{\substack{1\le i<s\\i\ \mathrm{odd}}} F_i^V
       -\sum_{\substack{1\le i<s\\i\ \mathrm{even}}} F_i^H .
 \end{aligned}
\end{equation}
It is important to combine the base intersections \emph{before}
applying an upper bound to an unknown differential order. At
\(\xi=0\), the intersections of the base representative of
\(Z_P-A_V\) with the horizontal and vertical components are
respectively
\[
 \frac1{D-1}-\sum_{\substack{1\le i<s\\i\ \mathrm{odd}}}Q^{-i-1}
     \ \ge0,\qquad
 \frac1{Q(D-1)}-\sum_{\substack{1\le i<s\\i\ \mathrm{even}}}Q^{-i-1}
     \ \ge0.
\]
Indeed, the two infinite series equal the corresponding first terms.
The only other possible nonzero boundary intersections are on the
critical rays \(\xi_j\), on which the pushforward of \(Z'_0\) vanishes
by \eqref{eq:geo-5.6}. Curves over base points push forward to zero.
Since \(A_HZ'_0=A_VZ'_0=0\), the same sign calculation with the
axes exchanged gives
\begin{equation}\label{eq:geo-6.3}
                        Z_X Z'_0\ge0 .
\end{equation}

\subsubsection{Cancellation at successive rays}

To bound \(Z_P\gamma_X\), keep the term
\(A_V\gamma_X=-QN\) from \eqref{eq:geo-3.4}. For the rest, the
nonnegative combined intersections at \(\xi=0\) allow us to replace
the horizontal and vertical normalized coefficients there by their
upper bounds \(Q\) and \(0\), respectively. At the critical rays
use the exact coefficients in \eqref{eq:geo-5.7}. If a coefficient
normalized by \(v(T)=1\) is \(u\) on each branch, the pushforward
coefficient is \(Na_*u\). This cancels the denominator \(a_*\) in
the slope-jump formula.

After these substitutions the \(\widehat Y_P\) expression evaluates
to \(QN/(D-1)\) as in \eqref{eq:geo-4.4}. For \(f_i\) the jumps
at \(0,\xi_{i+1},\xi_i\) are \(Q^{-i-1}\) times
\(1,-(i+1),i\), respectively. For an odd \(i\) the horizontal
term to be subtracted is therefore
\[
 DNQ^{-i-1}
       \bigl(Q-(i+1)\gamma_{i+1}^H+i\gamma_i^H\bigr)
        =DNQ^{-i-1}Q^{-i}=NQ^{1-2i}.
\]
For an even \(i\) the vertical term is
\[
 DNQ^{-i-1}
       \bigl(0-(i+1)\gamma_{i+1}^V+i\gamma_i^V\bigr)
        =NQ^{1-2i}.
\]
The two identities follow by subtracting consecutive partial sums in
\eqref{eq:geo-5.7}: the new summand is \(Q^{-i}\) precisely for
the chosen parity. These are evaluations after the common endpoint
substitution, not separate lower bounds obtained from an upper
bound at that endpoint. Each subtracted value is the negative of
the corresponding self-intersection in \eqref{eq:geo-6.1}.
Orthogonality and \eqref{eq:geo-4.2} now give
\begin{equation}\label{eq:geo-6.4}
 \begin{aligned}
 Z_P\gamma_X&\le Z_P^2
       =\frac{QN}{D-1}-N\sum_{i=1}^{s-1}Q^{1-2i}
       =\frac{QN}{D-1}D^{1-s}=:\mathcal E_s,\\
 Z_X\gamma_P&\le Z_X^2=\mathcal E_s .
 \end{aligned}
\end{equation}
Together with \eqref{eq:geo-6.3}, these are the three estimates
required in \eqref{eq:geo-3.5}.

\subsection{Conclusion of the geometric rank estimate}
\label{sec:geo-conclusion}

\begin{proof}[Conclusion of the proof of Theorem~\ref{thm:rank}]
Riemann--Roch and \eqref{eq:geo-6.3}--\eqref{eq:geo-6.4} imply
\[
 \begin{aligned}
 \chi(B_X+Z_P)-\chi(B_X)
    &=Z_P^2/2-Z_P\gamma_X\ge-\mathcal E_s/2,\\
 \chi(B'_P+Z_X)-\chi(B'_P)
    &=Z_X^2/2-Z_X\gamma_P+Z_XZ'_0\ge-\mathcal E_s/2 .
 \end{aligned}
\]
Adding \(\chi(C)\) and using \eqref{eq:geo-3.2} shows that the
sum of the Euler characteristics of \(B_X+Z_P,B'_P+Z_X,C\) is
at least \(-\mathcal E_s\). All three integral line bundles restrict
to \((Q-1,Q-1)\) on \(U\). At least one has Euler characteristic
at least \(-\mathcal E_s/3\), so \eqref{eq:geo-3.1} yields
\begin{equation}\label{eq:geo-7.1}
 \boxed{\begin{aligned}
   m&\ge a(a-Q)N-\frac{QN}{3(D-1)}D^{1-s},\\
   r_0&\le\frac{2n}{Q}+\frac{QN}{3(D-1)}D^{1-s}.
 \end{aligned}}
\end{equation}
Here \(m\) again denotes the code dimension, \(r_0=n-m\), and
\(aQ=2a^2/Q\). With \(q_*=D^s\) as above, \(N=q_*(q_*^2-1)\).
The remainder is \(QD(q_*^2-1)/(3(D-1))=O_Q(N^{2/3})\). No estimate
on a difference of dimensions of lower-degree codes is needed.
\end{proof}

\clearpage
\section{Packet transformations and recursive elimination}
\label{app:solver}

This appendix derives the blocks in \eqref{eq:sol-6} and
\eqref{eq:sol-7}, then supplies the recursion and implementation
bounds used in Section~\ref{sec:solver}. All vector spaces are over
$F$. We suppress identity factors on unused packet coordinates. For a
matrix $W$, write $W^{[r]}$ for entrywise exponentiation, and use
$[W,P]=WP+PW$ in characteristic two. In such a sum we use the
appropriate copies of the operators between the indicated label sets.

\subsection{Exposing the outer coefficient}

Use the group coordinate $w_e=T_xg=V_{tp}u$ on each edge. For labels
$p\in A_0$, $p'\in A_1$, $x\in B_0$, $x'\in B_1$ set
\[
 u_*=p+p',\quad v=x+x',\quad z_0=p^Q,\quad z_1=p'^Q,\qquad
 \Pi_i(Z)=\prod_{y\in A_i}(Z+y^Q).
\]
The interpolation coefficients in the two directions are
\[
 \kappa_{p'p}=\frac{\alpha(z_1)\beta(z_0)}{z_1+z_0},
 \quad\alpha(z_1)=\Pi_0(z_1),\quad\beta(z_0)=1/\Pi'_0(z_0),
 \qquad
 \lambda_{x'x}=c_0/v .
\]
Indeed the first expression is Lagrange interpolation. For the second,
the root polynomial of $B_0$ is constant and nonzero on $B_1$ because
translation by an element of $B_0$ permutes its factors. Its derivative
at each root is the same nonzero product of differences. Their ratio
is $c_0$.

Define operators in one label at a time by their blocks
\[
 \begin{aligned}
 P_{p'p}&=\kappa_{p'p}L_{V_{tu_*}},& R_{p'p}&=u_*^aP_{p'p},\\
 Y_{x'x}&=\lambda_{x'x}L_{T_v},& X_{x'x}&=v^a Y_{x'x}.
 \end{aligned}
\]
The other label is held fixed. The two paths give
$\Delta=YP+PY$. The outer change of basis at group coordinate $w_e$
uses $(w_e)_1^{[a]}$, where the subscript refers to the copy $K_1$.
It is a representation since $a$ is a power of two. In place of
$T_v$ and $V_{tu_*}$ the packet sees $T_{v^a}$ and $V_{\tau u_*^a}$,
respectively. The two products of these matrices have the same
off-diagonal entries, but the associated group permutations are
different. Keeping the permutations attached to their own terms gives
\[
 \begin{pmatrix}YP+PY&XP+PX\\0&YP+PY\end{pmatrix}
  +\tau\begin{pmatrix}XR&0\\YR+RY&RX\end{pmatrix}.
\]

We show that $X$ is invertible and record the kernels needed for the
next step. On switching the group coordinate from $w_e$ to $T_x w_e$,
the $x$-axis permutations disappear. Identify $B_1$ with $B_0$ by a
fixed translation. The scalar matrices are now commuting convolution
operators on the elementary abelian group $B_0$. For a kernel $f$, the
coefficient of its convolution square at a nonzero increment $h$
is zero: pair the summands indexed by $y$ and $y+h$. The zero-increment
coefficient is $\sum_y f(y)^2$. Interpolating a constant and comparing
the leading coefficients in interpolation on $B_1$ give
\[
 \sum_{y\in B_1}\frac{1}{y}=\frac{1}{c_0},\qquad
 \sum_{y\in B_1}y^i=0\quad(0\le i\le a-2).
\]
For the second identity the derivative of the root polynomial is again
constant at its roots. Since $y^{2a-2}=1/y$ there, we get
$Y^2=I$ and $X^2=c_0 I$ in the translated coordinates.
Consequently $K_x=X^{-1}$, from $B_1$ to $B_0$, has scalar kernel
$v^{a-1}$. The kernels of $K_xY$ and $YK_x$ on a common half have
the same formula, by expansion of
\[
 c_0\sum_{y\in B_1}(v+y)^{a-1}/y=v^{a-1}.
\]
The formula also holds for $YK_xY$ by commutativity and $Y^2=I$.
Returning to $w_e$ reinstates $L_{T_v}$ in each of these kernels.

Left multiply the transformed defect by $\operatorname{diag}(K_x,I)$,
right multiply by $\operatorname{diag}(I,K_x)$, then multiply on both
sides by $\left(\begin{smallmatrix}I&0\\Y&I\end{smallmatrix}\right)$.
The constant upper right block before the two shears is
$K_x(XP+PX)K_x=PK_x+K_xP$. The constant upper left block after them
is $K_x(YP+PY)+[K_x,P]Y=[K_xY,P]$; the lower right block is
$[YK_x,P]$. The lower left block is
$Y[K_xY,P]+(YP+PY)K_xY=[YK_xY,P]$.
In the linear coefficient the lower left block cancels, since
$YR+RY+YR+RY=0$. Thus the full matrix is
\begin{equation}\label{eq:sol-4}
 \tau\operatorname{diag}(R,R)+
 \begin{pmatrix}
 {[K_xY,P]}&{[K_x,P]}\\
 {[YK_xY,P]}&{[YK_x,P]}
 \end{pmatrix}.
\end{equation}
The two column groups now have $x$-labels in $B_0,B_1$ respectively;
the two row groups have the same convention. Hence the four constant
blocks are the four restrictions of one commutator with $P$, using the
kernel $v^{a-1}L_{T_v}$ on \emph{all} $x,x'\in F$.

Change the group coordinate to $V_{tp}w_e$ on columns and
$V_{tp'}w_e$ on rows. The permutation in $R$ disappears since
$V_{tp'}V_{tu_*}V_{tp}=I$. As $a=Qb$, the coefficient of $\tau$
at each $x$ is
\[
 R_0=\bigl[\alpha(z_1)\beta(z_0)(z_1+z_0)^{b-1}\bigr]\otimes I_N .
\]
Moving the $V$ factors through the two products in the constant term
gives its $(p',x';p,x)$ block
\begin{equation}\label{eq:sol-5}
 \kappa_{p'p}v^{a-1}\bigl(F_p(v)+F_{p'}(v)\bigr),
 \qquad F_y(v)=L_{V_{ty}T_vV_{ty}} .
\end{equation}

\subsection{Pivot directions and the middle coefficient}

Every coefficient in the binomial expansion of $(z_1+z_0)^{b-1}$
equals one in $F$, since $b$ is a power of two. The scalar part of
$R_0$ therefore factors into two diagonally scaled Vandermonde
matrices and a reversal of $b$ coordinates. Its rank is $b$, and any
$b$ rows crossed with any $b$ columns give an invertible submatrix.
Choose such a submatrix for each right star; their direct sum is $J$.

For $m_*=a-b$, take the other rows and columns to be
\[
 \ell_i(p')=\frac{z_1^i}{\alpha(z_1)\Pi'_1(z_1)},\qquad
 r_j(p)=\frac{z_0^j}{\beta(z_0)\Pi'_0(z_0)},\qquad
 0\le i,j<m_* .
\]
These are left and right null vectors of $R_0$ on each group position:
the largest exponent in the corresponding leading-coefficient
interpolation formula is $(m_*-1)+(b-1)=a-2$.
The vectors on either side are independent by the Vandermonde
property, and their spans meet the chosen pivot coordinate spaces
trivially by nonsingularity of the pivot submatrix. Hence the changes
of coordinates are invertible. To obtain the lower block, we multiply
\eqref{eq:sol-5} on the left and right by the corresponding null
vectors. For fixed $p$ the coefficient of $F_p(v)$, apart from
$v^{a-1}$, equals
\[
 \frac{z_0^j}{\Pi'_0(z_0)}
 \sum_{p'\in A_1}\frac{z_1^i}{\Pi'_1(z_1)(z_1+z_0)}
 =\frac{z_0^{i+j}}{\Pi'_0(z_0)\Pi_1(z_0)}
 =z_0^{i+j}.
\]
The first equality interpolates $Z^i$ on the roots of $\Pi_1$ at
$z_0$. The second differentiates $\Pi_0\Pi_1=Z^D-Z$ at $z_0$.
The $F_{p'}(v)$ term gives $z_1^{i+j}$ in the same way. This proves
\eqref{eq:sol-6}, with
\[
 H_{(i,x'),(j,x)}=v^{a-1}\sum_{y\in F}(y^Q)^{i+j} F_y(v).
\]

In the lower block let the basis at right-star index $u$ change by
the representation
$D_2 u_2^{[b]} D_2^{-1}$ with $D_2=\operatorname{diag}(1,t_2^{-b})$.
The identity
\[
 \operatorname{diag}(1,t_2^{-1}) V_{t_2y}T_vV_{t_2y}
      \operatorname{diag}(1,t_2)
 =I+t_2v\binom{1}{y}(y,1)
\]
shows that the new lower block is affine in $\nu=t_2^b$.
For its linear coefficient, swap the two column components, so that
the outer product uses $(1,P_y)^\top$ and $(1,P_y)$ with $P_y=y^b$.
The powers $(y^Q)^i=P_y^{2i}$ thus yield all exponents
$0,\ldots,2m_*-1=D-Q-1$ on the row side, and likewise on the column
side. Moreover
\[
 v^{a+b-1}=(X_x+X_{x'})^{Q-1}
           =\sum_{i=0}^{Q-1} X_x^i X_{x'}^{Q-1-i}.
\]
Indeed $a(Q-1)-(a+b-1)=(b-1)(D-1)$, and both powers vanish at zero.
For fixed $y$, $F_y(v)$ moves the right-star index from the edge at $x$
to the edge at $x'$ of the same left star: both have left group index
$T_xV_{ty}u$ when the first right group index is $u$. It follows that
the sum over $x$ with kernel $(X_x+X_{x'})^{Q-1}F_y(v)$ is precisely
$U J_Q U^\top$ on edges, in right-star order. The remaining factors
$P_y^i,P_y^j$ give $S^\top$ and $S$. This proves \eqref{eq:sol-7}.
Neither this basis change nor the permutation of the columns acts on
the outer power index.

\subsection{Elimination on a restricted rectangle}

We now work with the square map $\Psi$ from the proof of
Lemma~\ref{lem:sol-readout}. On the rectangle put
\[
 Z=X_x^a=x^{D/4},\qquad Y=P_p^a=p^{Q/4}.
\]
Here $Y$ denotes a label function, not the earlier interpolation
operator. These equalities hold as functions on $F$, and
$Z^2=X_x$, $Y^2=P_p$, $Z^Q=x^{Q/4}$, $Y^Q=p^{D/4}$.
Both label sets are still additive cosets because taking a power of
two is additive and bijective on $F$.

On each left star, interpolate in $Z$ to degree $<2Q$,
differentiate once, and evaluate again. Call the resulting operator
$A'$. Define $B'$ in the same way on right stars, in $Y$.
In characteristic two, the polynomials of degree $<2Q$ killed by
derivation are exactly the even polynomials. Thus
\[
 \ker A'=\operatorname{im}U_X,\qquad
 \ker B'=\operatorname{im}U_P.
\]
Every edge vector $q$ is uniquely of the form $q_0+Zq_1$ with
$q_0,q_1\in\ker A'$ and $q_1=A'q$. In particular the left even part
is $\mathcal E_Z q=q+ZA'q$. The right even part is
$\mathcal E_Yq=q+YB'q$. These statements hold componentwise for
arbitrary packet spaces.

For pointwise multiplication $M_f$ by a label function $f$, put
\[
 J'_0=A'B'+B'A',\qquad C_Z=[A',M_{Z^Q}],\qquad C_Y=[B',M_{Y^Q}].
\]
The root polynomial of the additive coset has the same nonzero
derivative at every root. Differentiating a Lagrange basis polynomial
at a different root therefore gives $1/(Z+Z')$. In the commutator
the diagonal vanishes, and the off-diagonal entries become
$(Z^Q+Z'^Q)/(Z+Z')=(Z+Z')^{Q-1}$. The formula is zero on the
diagonal as well. If $U_Z,U_Y$ are the respective degree-$<Q$
evaluation matrices and $R_*$ reverses the $Q$ coefficients at each
star on the indicated side, expansion yields
\begin{equation}\label{eq:sol-9}
 \begin{aligned}
 C_Z&=U_Z R_* U_Z^\top,&
 C_Y&=U_Y R_* U_Y^\top,\\
 \Psi_*&=[\,U_Z\ \ U_Y\,]=\Psi^{[a]} .
 \end{aligned}
\end{equation}
The edge reindexing matrices have entries in $\{0,1\}$, so they are
unchanged by the field automorphism.

Use copies $K_\theta,K_\sigma$ of $K$ with generators
$\theta=t_\theta^{D/4}$ and $\sigma=t_\sigma^{Q/4}$. For a packet
in $K_\theta^2\otimes_F K_\sigma^2\otimes_F F^{w'}$ the representation
on the first two factors is
\[
 \rho(z)=z_\theta^{[D/4]}\otimes z_\sigma^{[Q/4]}.
\]
Change the unknown left and right coefficient packets by $\rho(g)$
and $\rho(u)$ at their respective stars. For an original right-hand
side $b_e$ on edge $e$ define the four components of
$\rho(V_{tp})\rho(u)b_e$ to be $d_{00},d_{10},d_{01},d_{11}$,
with the first index varying fastest. Since $u=V_{tp}T_xg$ and
$V_{tp}^2=I$, the equation in the new coordinates is
\[
 (T_Z\otimes T_{Z^Q})L+
 (V_{\theta Y^Q}\otimes V_{\sigma Y})R
 = (d_{00},d_{10},d_{01},d_{11})^\top.
\]
Here $L_{ij}$ and $R_{ij}$ are evaluations of the transformed
coefficients and lie in $\ker A'$ and $\ker B'$, respectively.
The tensor factors above act on their own component indices; the
multiplications by $\theta,\sigma$ act on their own power indices.

Write the four entries of the upper-sheared left side as
$f,u_1,q,v_1$. Expanding both products, the required equalities are
\[
\begin{array}{ll}
 v_1=L_{11}, & f+d_{00}=R_{00},\\
 q=L_{01}+Zv_1, & q+d_{01}=R_{01}+\sigma YR_{00},\\
 f+Z^Qq=L_{00}+ZL_{10},&
 v_1+d_{11}+\theta Y^Q(q+d_{01})=R_{11}+\sigma YR_{10},\\
 u_1=L_{10}+Z^Qv_1,& u_1+d_{10}=R_{10}+\theta Y^Q R_{00}.
\end{array}
\]
For any $q$, the first three rows have a unique solution for the
displayed quantities other than $u_1$. Explicitly set
\[
\begin{aligned}
 v_1&=A'q,& f&=d_{00}+\sigma^{-1}B'(q+d_{01}),\\
 l&=f+Z^Qq,& r&=v_1+d_{11}+\theta Y^Q(q+d_{01}),\\
 L_{11}&=v_1,&R_{00}&=f+d_{00},\\
 L_{01}&=\mathcal E_Zq,& R_{01}&=\mathcal E_Y(q+d_{01}),\\
 L_{00}&=\mathcal E_Z l,& R_{11}&=\mathcal E_Y r,\\
 L_{10}&=A'l,& R_{10}&=\sigma^{-1}B'r .
\end{aligned}
\]
In particular every reconstructed component belongs to its required
kernel. The last row is consistent precisely when
\[
 \sigma\bigl(L_{10}+Z^Qv_1+d_{10}+R_{10}+\theta Y^Q R_{00}\bigr)=0 .
\]
Substitution replaces the left side by
\[
 \begin{aligned}
 &\sigma(A'd_{00}+d_{10})+A'B'(q+d_{01})+B'A'q+B'd_{11}\\
 &\hspace{20mm}+\sigma C_Zq+\theta C_Y(q+d_{01}) .
 \end{aligned}
\]
We have therefore reduced the four-component problem to
\begin{equation}\label{eq:sol-10}
 (J'_0+\sigma C_Z+\theta C_Y)q
 =\sigma(d_{10}+A'd_{00})+B'd_{11}+(A'B'+\theta C_Y)d_{01}.
\end{equation}
Even for an approximate solution $q$, only the $10$ equation can
have an error, exactly the residual of \eqref{eq:sol-10} multiplied
by $\sigma^{-1}$. Interpolate the recovered even parts in $X_x,P_p$
and undo the changes of basis. All these operations are linear, and
the absolute residual rank does not increase. In particular
the multiplications in the right-hand side and in recovery are exact.

\subsection{Solving along diagonals}

Use the power bases of $\theta$ and $\sigma$ on the two extension
factors. Replace the two multiplications on the left of
\eqref{eq:sol-10} by cyclic forward shifts. Each replacement changes
only the last column of one power-index matrix and thus has rank at
most $sn_0w'$ after including the other index. Write $q_{[r]}$ for
the $s$ groups of unknowns with power indices $(i,j)$ satisfying
$i+j=r\bmod s$. Both shifts send diagonal $r-1$ to diagonal $r$,
while $J'_0$ stays on the same diagonal. In output diagonal zero
delete $J'_0q_{[0]}$, at an additional cost of at most $sn_0w'$ in
rank. The equation for diagonal zero now determines a system for
$q_{[s-1]}$ alone. Continue with the equations for
$r=s-1,s-2,\ldots,1$, moving $J'_0q_{[r]}$ to the right using the
already computed values. This is a fixed serial order with no
circular dependence.

The block from diagonal $r-1$ to diagonal $r$ equals
$C_Z\otimes\Pi_Z+C_Y\otimes\Pi_Y$ up to the inner packet identity,
where the two permutations between the diagonals need not coincide.
By \eqref{eq:sol-9} this is
\[
 (\Psi_*\otimes I_s)
 \operatorname{diag}(R_*\otimes\Pi_Z,R_*\otimes\Pi_Y)
 (\Psi_*^\top\otimes I_s).
\]
To obtain a right solver for $\Psi_*\otimes I_{w'}$, apply
$c\mapsto c^a$ to all the scalar coefficients of a right solver for
$\Psi\otimes I_{w'}$. This preserves rank and wiring, and applies
no automorphism to the input. Transpose the new solver in the actual
$F$-scalar basis to obtain one for $\Psi_*^\top\otimes I_{w'}$;
\eqref{eq:sol-sides} preserves its residual rank.
Solve the first factor, undo the middle permutation, and solve the
last factor. For the product of two maps with right solvers the
identity
\[
 I-PQ' S_{Q'} S_P
   =(I-PS_P)+P(I-Q'S_{Q'})S_P
\]
bounds the residual rank by the sum of the two residual ranks.
The $s$ copies on this diagonal thus cost at most $2sE_{j-1}w'$ in
rank. Summing over the diagonals and restoring the three omitted
terms yields
\[
 E_jw_j\le 2s^2E_{j-1}w'+3sn_0w'.
\]
Here errors from prior diagonals affect the next right-hand side,
not the image of its residual map. Restoring any omitted operator
$D'$ changes a residual by $D'$ times the computed solution map, of
rank at most $\operatorname{rank}D'$. This proves the rank part of
\eqref{eq:sol-rec}.

\subsection{Communication, layout, and the two back substitutions}
\label{sec:solver-layout}

A site stores a coefficient group at a star or a packet at an edge
position. An evaluation, its transpose, differentiation, or extraction
of an even part can be implemented by bringing the incident data to
the star and distributing its outputs to the incident positions.
The number of scalar transmissions for any one such operation on a
rectangle is $O_Q(n_0)$ per unit of width: every position has two
incident stars and the star degrees depend only on $Q$. A power-basis
change or shift acts at a single site. All changes of group index
that require movement between sites are permutations, implemented by
one-to-one links. The products $A'B',B'A'$ use two successive star
operations, with intermediate data sent between the corresponding
sites. No dense operation across different group positions is free.

A linear program can be transposed without increasing the number of
transmissions: start with an adjoint variable at each output, reverse
the list of operations, and for each local linear operation add its
transpose applied to the output adjoints to the input adjoints. For
each transmission, return its adjoint on the same link. The bilinear
pairing of the pending adjoints with the pending original variables
is unchanged by each reverse step, proving that the resulting program
computes the transpose. All state needed for accumulation can be
kept locally.

At depth $j$ the nonrecursive cost has three sources. The basis
changes and star operations use a bounded number of passes over
width $w_j$. The $s$ diagonal updates each have width $sw'$. Finally
there are $2s^2$ dispatches and returns at width $w'$, in addition to
the work inside the subcalls. Each pass or handoff uses only star
operations and permutations of the types just described. Thus there
are constants $a_Q,b_Q,d_Q$ independent of $j$ and $s$ for which
\[
 C_jw_j \le n_0\bigl(a_Qw_j+b_Qs^2w'+2d_Qs^2w'\bigr)
             +2s^2 C_{j-1}w'.
\]
Since $w_j=4s^2w'$, division gives \eqref{eq:sol-rec} with
$c_Q=a_Q+b_Q/4+d_Q/2$. Use one private set of edge and star sites per
depth. At each depth reuse one child graph for every subcall, with
separate states and a fixed sequential order. A site has links only
to its bounded set of neighbors at that depth and to corresponding
ports at adjacent depths. Transposition reverses the order and
directions of use, not the physical adjacency. This makes the
degree independent of $j$ and $s$ without discounting any transmission.
Forming sections at the $2QN$ right stars and collecting the $Q/2$
rectangles of output costs $O_Q(nw)$ including the recursive calls.

For clarity, let $H^{(0)}+\nu H^{(1)}$ be the lower block after the
middle change of basis and column permutation, with $H^{(1)}$ given by
\eqref{eq:sol-7}. Its two compressed coefficients are
\[
 D_i=B_T(H^{(i)}\otimes I_w)B_T^\top,\qquad i=0,1 .
\]
Each is an operator of order $dw$. Suppressing outer powers,
the lower block is now $D_0+\nu D_1$ with $s$ middle power indices.
Denote the corresponding transformed cross blocks by
$\widetilde F_1,\widetilde G_1$ and the upper blocks, extended over the
middle packet, by $\widetilde J,\widetilde E$.
After scaling just the upper row the compressed matrix becomes
\[
 \begin{pmatrix}
  \widetilde J&0\\
  \widetilde G_1&D_0+\nu D_1
 \end{pmatrix}
 +\tau^{-1}
 \begin{pmatrix}
  \widetilde E&\widetilde F_1\\0&0
 \end{pmatrix}.
\]
Within the first matrix the lower solve uses $D_1+\nu^{-1}D_0$.
The $D_i$ have no action on the middle power index; neither matrix
in the display acts on the outer power index. Thus the two truncated
substitutions of Section~\ref{sec:solver} apply independently, even
though the cross blocks can mix middle coordinates. Multiplying rows
by a unit and applying the same scaling to the right-hand side
preserves the residual rank when the scaling is undone.

At each outer power, the upper inverse consists of local pivot solves.
For the lower solve, each of $s$ middle powers uses a bounded number
of applications of $B_T$, $B_T^\top$, star operations, and group
permutations at width $w$. The fixed coefficients $H^{(i)}$ require
only these star operations and permutations: explicitly, for each
pair $x,x'$ the sum over $y$ in the expression for $H$ has at most
$D$ terms, each with a single permutation $F_y(x+x')$.
For the upper and cross blocks, use the coefficient operators of
\eqref{eq:sol-4} and \eqref{eq:sol-5} directly. In particular, when
processing one outer power, a constant coefficient acts on its
remaining $O(sw)$ coordinates, not on all $B$ coordinates of a new
outer packet. The two paths, coordinate changes and projections
therefore cost $O_Q(nsw)$ per outer power. Intermediate terms can
be recomputed with the same bound. The total is $O_Q(ns^2w)=O_Q(nB)$.
As in the recursion, the same finite types of star and permutation
sites are reused for successive powers, so the number of neighbors
of each site stays bounded in terms of $Q$.

Finally, before the readout reaches $B_T$ the operations along $x$
preserve the left-star index $T_xw_e$ and the operations along $p$
preserve the right-star index $V_{tp}w_e$. The outer row operations
take place at $p'\in A_1$ and the outer column operations at
$p\in A_0$; the middle representation is local to the right star.
Thus one can send the upper pivots directly, and for the lower block
send just the selected right-star coordinates before any mixing of
different right stars by $B_T$. The transpose on the column side
has the reverse interface. The full back substitutions, including
any repeated uses of the transformed blocks, run on private copies
of the solver sites beyond that interface. Their only input is
$\mathcal R\bar\Delta x_0$, already available in the central network
as the difference of the two readouts. All intermediate states can
be retained there, so no second reading of the external data is
required. This establishes
the interface assertion of Proposition~\ref{prop:solver}.

\clearpage
\section{Physical ports and short paths}\label{app:wiring}

\subsection{Where to cut the readouts and injections}

We give the wiring for Lemma~\ref{lem:module-interface}. A star in the
base graph can be represented by several distinct physical vertices.
All copies project to that star. A link between copies of one star
projects to a stationary step; a link between opposite stars projects
to the corresponding base edge. We charge every such link that is
used, including those projecting to a stationary step. Only the
periphery needs this projection; the central network has no contact
with it after the marks are removed.

Consider first a readout. In the edge coordinates $w_e$,
changing $x$ to $x'$ by $T_{x+x'}$ preserves the left-star label
$g=T_xw_e$. Changing $p$ to $p'$ by $V_{t(p+p')}$ preserves the
right-star label $u=V_{tp}w_e$. Thus the outer changes in the $x$
coordinate act at left stars, and the subsequent projection in the
$p$ coordinate acts at right stars. To switch between these locations
we transmit on the appropriate base incidence. Changes of packet basis
at a fixed position require no change of location. In particular,
using both halves of the $x$ axis requires only the blocks $E_{10}$
and $E_{11}$ on the readout side: the $p$ labels are in $A_1$.
On the injection side the reversed sequence of locations uses $p$
in $A_0$, hence only $E_{00}$ and $E_{01}$.

After the projection the following groups suffice for one readout.
\begin{itemize}
\item The upper block uses $b$ pivot coordinates for each of the
$DN$ right stars. Each coordinate has width $B/2$: the two outer
components have already been indexed by the two halves of the $x$
axis.
\item The lower block uses only the $2QN$ right stars selected by
$B_T$. At each such star the $a-b$ lower coordinates split into two
components each, giving $2(a-b)=D-Q$ groups of width $B/4$.
The middle change of basis uses the same right-star label. Cut at
these groups, leaving the choice of a representative and all
operations of $B_T$ that mix right stars in the central network.
\end{itemize}
For an injection use the upper column coordinates and cut the
transposed lower operation at exactly the reverse interface. In
particular, the output of $B_T^\top$ is supported on the selected
right stars. In either direction pad each group to width $B$ with
zeros and retain just its specified coordinates on receipt. There are
at most
\[
 bDN+2QN(D-Q)\ \le\ (b+2Q)DN
\]
marks per interface. Each round consists of two such interfaces,
so its count is at most $5QDN=(20/Q)n=5n/16$.
The sites used for back substitution are private to the central
network: they are never shared with the periphery. Within that
network successive calls at a given depth reuse the same sites
and links, with separate state. Neither external interface is
called a second time.

The central region can realize subtraction of the two readouts and
duplication for the two injections by connecting corresponding
positions, using a constant number of links per position. Its
remaining cost and degree bounds are those of
Proposition~\ref{prop:solver}. On the periphery, each instance of a
star operation uses only the $D$ incident labels and a fixed number
of copies for each label. There are $O_Q(n)$ such positions, and
each incidence carries $O_Q(B)$ scalars in the fixed set of outer
operations. Give each slot endpoint and each mark endpoint its own
leaf port, attached to its local copy by one private link. This costs
$O_Q(nB)$ scalar transmissions in total and keeps the number of
distinct neighbors bounded in terms of $Q$. In particular, a
different packet component or a later use of the same pair of
locations does not create a new neighbor. No degree bound on the
eventual expansion into unit channels is used here.

\subsection{Projection to the base graph}

We now specify which copies may touch each other. In the unmarked
graph no link runs between the periphery and the central region.
An inbound mark starts at a peripheral readout and ends at the
central solver. An outbound mark starts in the central solver and
ends at a peripheral injection. The two ports of every mark are
therefore disconnected. For the other distance
claim, give each projected traversal of $E_{00}$ weight $+1$ from
left to right and $-1$ from right to left, and all other steps
weight zero. These are integer weights, irrespective of the field
of the protocol.

The main branch starts at $A_0$, uses $E_{01}$ to reach $B_1$,
then $E_{11}$ to reach $A_1$, and $E_{10}$ to reach $B_0$. Here and
below a set of labels denotes the stars with those labels. The
middle $E_{11}$ transmission delivers the values of $\bar F_+$
to the left stars for the inverse of $\bar F_-$. The readout from
that intermediate block uses private stars and attaches only there.
The second copy of $\bar M$ has the same layout but different
vertices, meeting the main branch only at corresponding output
locations. All these links have weight zero.

The auxiliary $\bar F_-$ branch begins with a link for each
$E_{00}$ position. The link leaves the local source site to which
the input leaf port is attached, not the leaf port itself. It goes
to a \emph{private} copy of the $B_0$ star, not to the output star.
The branch then uses $E_{10}$ to reach
$A_1$ and produces the $E_{11}$ values locally there. Its own readout
uses only $E_{10},E_{11}$. The only contacts of this entire branch
with the rest of the unmarked periphery are the initial links from
the sources. In particular the two readouts do not share vertices.

Finally the two injection networks use separate copies of the stars
in $A_0,B_0,B_1$. One attaches only to the main outputs in $B_0$.
To deliver a value from $A_0$ to its output in $B_0$ it really
traverses the corresponding $E_{00}$ incidence. The other attaches
only to the inputs in $A_0$ of the second copy of $\bar M$. Within
each injection network the signed edge weights are differences of
the potential $\mathbf 1_{B_0}$ evaluated at the endpoints.

More explicitly, a potential on the entire unmarked periphery is
given by the following table. The value in the last column is assigned
to each physical vertex of the indicated part, using the projected
star for the indicator.
\[
\begin{array}{ll}
 \text{Part} & \text{Potential}\\ \hline
 \text{Main and second copies of }\bar M,\ \text{main readout}&0\\
 \text{Auxiliary branch beyond the source links, with its readout}&1\\
 \text{Injection attached at the main outputs}&\mathbf 1_{B_0}-1\\
 \text{Injection attached at the second inputs}&\mathbf 1_{B_0}
\end{array}
\]
At a zero-weight attachment the potentials agree. On an initial
source link of the auxiliary branch the potential rises from zero
to one, exactly the weight of that traversal. Thus on every oriented
link the weight is the potential at the end minus its value at the
start. Both ports of a slot have potential zero. Every walk between
them therefore projects to a walk of weight zero.
Closing this walk with the reverse of the base edge
indexing that slot gives weight $-1$. A closed walk in a forest
traverses each edge equally often in both directions, so the support
of this walk contains a cycle. The base girth is at least $4s$.
Projection does not increase length, and only the closing edge was
added. Thus the original path has length at least $4s-1$, proving
Lemma~\ref{lem:module-interface}.

\subsection{Bounding the number of neighbors before sampling}

\begin{lemma}[Degree of the physical module layout]\label{lem:port-degree}
Before exposing any assignments, one can arrange that every site
has at most three distinct neighbors, including its reserved external
link, if any. This changes neither the module transfer nor the number
of marks. The module still uses $O_Q(nB)$ scalar transmissions, and
the two distance conclusions of Lemma~\ref{lem:module-interface} persist.
\end{lemma}

\begin{proof}
First bound the number of fixed internal neighbors by some $M_Q$
independent of $s$. As detailed in Section~\ref{sec:solver-layout},
permutations of power indices are local operations on a packet,
whereas permutations of group positions use physical links.
In the periphery a star has $D$ incident
positions in each of a fixed number of copies. In a rectangle
an edge position has two incident stars and a star has $2Q$
positions. A group permutation connects a position to one position
in the next copy. There are only boundedly many such types of links
for fixed $Q$: their labels range over $F$, and changing a packet
basis at a fixed group index adds no link. In the recursive
implementation a site also meets a bounded number of corresponding
ports at the two neighboring depths. All subcalls at one depth
reuse those links, in either direction. A separate local state per
call is allowed; it is not a new neighbor. Finally, each slot or mark
port is a separate leaf. This list bounds $M_Q$ before assigning any
external partner.

For an explicit degree bound, leave the leaf ports in place.
Replace each other site of internal degree $d$ by a private path
with $\max(1,d)$ vertices, assigning each of its fixed incident
links to a different vertex. Keep the old state at one end. For
each old scalar send, first carry the symbol to its assigned vertex,
cross the old link and deliver it to the receiving state. Serializing
these steps in place of that send costs at most
$(M_Q-1)+1+(M_Q-1)=2M_Q-1$ transmissions.
The transfer is unchanged. Contracting each private path sends walks
to walks of no greater length in the old graph. For the periphery
one can also copy the old potential to every vertex of the path.

A path vertex has at most two path neighbors and one other neighbor.
An unsplit leaf port has one fixed neighbor and at most one external
link, with its partner still unspecified. A private replacement path
at the last level has internal degree two. Hence we may take
$\Delta_Q=3$ in the exploration below. The bound is on the physical
adjacencies of the recursively wired computation before adding the
final hub and expanding repeated transmissions into unit channels.
\end{proof}

\subsection{Exposing the random assignments in both directions}

Fix a slot of one root module. We bound the probability that its ends
are joined by a path of length less than $L$. Work with the
undirected graph, with one adjacency per distinct pair of physical
locations, as in Section~\ref{sec:wiring}. Use the layout in
Lemma~\ref{lem:port-degree}, fixing the path vertices and the local
order of the links before sampling. Take $L<4s-1$.

\paragraph{A short path forces a cycle of assignments.}
If a short path exists, take one that is simple. It cannot traverse
a last-level replacement path, whose internal vertices are private
and whose length is $L$. Each assignment of a mark to a child slot
defines one edge of a multigraph on modules, representing both of the
physical links for that assignment. Record the edges used by the
path, counting an assignment only once even if both its links occur.
The resulting support is connected, since the path starts and ends
in the same module. An empty edge set is ruled out by the unmarked
distance within that module.

If the support were a tree, choose a leaf different from the starting
module. The path must enter and leave it, and cannot reuse a physical
link. Thus it must traverse the two different links of the unique
incident assignment. Between them it stays inside the unmarked leaf
module. If the leaf is the child in that assignment, the intervening
path joins the ends of one slot and has length at least $4s-1$.
If the leaf is the parent, the intervening path joins the disconnected
ports of one mark. Both are impossible. This proves the cycle claim,
including the possibility of a cycle of two parallel assignments.

\paragraph{A fixed walk instruction.}
For one round at level $\ell$, complete the set of parent marks by
dummy marks to size $nJ_{\ell+1}$, the number of child slots. A
uniform bijection gives exactly the desired uniform injection on
the real marks. Use a separate degree-one dead end for each of the
two ports of each dummy mark. For the distance argument we can
include their links to the child ports: these links cannot belong
to a simple path between root endpoints. No dummy link is needed in
the computation. Use independent bijections for different rounds
and groups.

Before any matching is sampled, number the incident links locally at
each vertex, including a reserved number for each matching interface.
The numbers do not encode the opposite endpoints. Consider a fixed
string of fewer than $L$ instructions, each selecting a local number
in $\{1,\dots,\Delta_Q\}$. Start at the fixed input port and stop on
an invalid instruction or a dummy endpoint. A first traversal of
either link of an assignment exposes its matched pair of slots and
therefore \emph{both} links. Future traversals of either link do not
reveal a new assignment.

Conditioned on this history, the unexposed part of each bijection
is uniform on the remaining slots. This holds for a query from the
child as well as from the parent, since the inverse of a uniform
bijection is uniform. At most $L$ assignments have been exposed,
and at most $L+1$ real modules have been visited. In the relevant
pool each visited module accounts for at most $n$ real slots: on
the child side this is the slot count, and on the parent side it
follows from the mark budget for one round. The dummy endpoints are
not part of any real module. Thus the conditional probability that a
new assignment leads to a previously visited module is at most
\[
 \frac{(L+1)n}{nJ_{\ell_*}-L}.
\]
Until such an event occurs, every newly exposed assignment attaches
a fresh module and the exposed support is a tree. Hence a successful
short path must have incurred this event at some query.

\paragraph{All paths from the specified port.}
There are at most $L$ queries per string and at most
$(\Delta_Q+1)^L$ strings, allowing a stop instruction. A union bound
therefore gives
\[
 \Pr(\text{specified root slot has distance less than }L)
 \ \le\ (\Delta_Q+1)^L\,L\,\frac{(L+1)n}{nJ_{\ell_*}-L}.
\]
Since $J_{\ell_*}\ge n^4(3/8)^{\ell_*}
=n^4/(\log n)^{O(1)}$ and $\log n=3s\log D+O_Q(1)$,
we may take $c=1/\log(2D)$. Indeed, $D=2^{12}$ and $\Delta_Q=3$,
so $c\log(\Delta_Q+1)=2/13<1$ controls the number of strings.
The separate comparison $3c\log D=36/13<4$ ensures
$L=\lfloor c\log n\rfloor<4s-1$ for large $s$. The probability is
therefore $o(1)$ uniformly in the chosen root slot. This
argument does not require independence between the bad-slot events.

\clearpage
\section{Why the upper bound depends on the number of sessions}
\label{app:flowcut}

For completeness we give the flow--cut argument in the notation of
Section~\ref{sec:model}. This is the classical upper bound
\cite{ar,llr}, not a new part of the lower-bound construction. We use
distances to random subsets at several scales, as in Bourgain's
embedding argument~\cite{bourgain}.
Only terminals need to be sampled, even though a coordinate must be
defined on the entire graph.

\begin{proposition}\label{prop:flowcut}
For $k\ge1$ independent unit demands on a connected undirected graph
with unit capacities, let $q$ denote the number of distinct terminals
and let $J=1+\lceil\log_2 q\rceil$. Then $\Phi\le 20J\flow$.
\end{proposition}

\begin{proof}
\emph{Step 1: a length certificate for the routing optimum.}
Send one unit for each pair, temporarily ignoring the capacities.
Let $\mathcal L\subset\mathbb R^E$ be the set of resulting load
vectors. This is the linear image of a product of simplices over
the finite sets of simple paths, hence compact and convex.
Write $M=\min_{u\in\mathcal L}\max_e u_e$. We have $0<M<\infty$,
and rescaling the path weights in both directions gives $\flow=1/M$.
The open convex set $\{v:v_e<M\text{ for every }e\}$ is disjoint
from $\mathcal L$. Finite-dimensional separation gives a nonzero
linear functional $\ell$ whose infimum on $\mathcal L$ is at least
its supremum on this open set. Every coordinate of $\ell$ is
nonnegative, since the open set is unbounded in every negative
coordinate direction. Normalize $\sum_e\ell_e=1$. The supremum is
then $M$, and any minimizing load vector for $M$ has $\ell$-cost
at most $M$. Consequently the shortest-path pseudometric $d_\ell$
satisfies
\[
  \sum_i d_\ell(s_i,t_i)=\min_{u\in\mathcal L}\ell\cdot u=M.
\]
Indeed, for fixed lengths, the $k$ unit flows minimize independently
by taking shortest paths.

\emph{Step 2: one coordinate gives a cut inequality.}
For a real function $f$ on the vertices, apply the definition of
$\Phi$ to $\{v:f(v)\le r\}$ and integrate over $r$. Each pair of
values contributes the length of the interval between them.
Cuts separating no demand contribute zero to the left. This proves
\begin{equation}\label{eq:level-cuts}
 \Phi\sum_i |f(s_i)-f(t_i)|
 \le \sum_{uv\in E}|f(u)-f(v)|.
\end{equation}
All integrands are step functions, so the integral can equivalently
be taken as a finite sum.

\emph{Step 3: select the scale at each radius.}
For $j=1,\ldots,J$ include each distinct terminal independently in
$S_j$ with probability $p_j=2^{-j}$. Take $f_j(v)=d_\ell(v,S_j)$,
using the constant zero function when $S_j$ is empty. Each coordinate
is 1-Lipschitz. We claim that for any two terminals $x,y$,
\begin{equation}\label{eq:expected-stretch}
 \sum_{j=1}^J\mathbb E|f_j(x)-f_j(y)|\ge d_\ell(x,y)/20.
\end{equation}
If $\delta=d_\ell(x,y)>0$, fix $0\le r<\delta/2$. The closed balls
of radius $r$ at $x,y$, restricted to the terminals, are nonempty
and disjoint. Let $m$ be the larger cardinality. Choose
$j=1+\lceil\log_2 m\rceil$, so $1/4<p_j m\le 1/2$.
The probability that the larger ball is hit is at least
$1-\exp(-p_j m)\ge1/5$, using $\exp(1/4)\ge5/4$.
The probability that the smaller ball is missed is at least
$1-p_j m\ge1/2$. Independence gives probability at least $1/10$
that $r$ separates the two coordinate values. On this event the
sample is nonempty. The index $j$ may change with $r$, but the
\emph{sum} of separation probabilities is at least $1/10$ at every
such radius. Integrating from zero to $\delta/2$ proves
\eqref{eq:expected-stretch}. The case $\delta=0$ is immediate.

Finally sum \eqref{eq:level-cuts} for these coordinates and take
expectations. Each edge contributes at most $\ell_e$ per coordinate.
Hence $\Phi M/20\le J\sum_e\ell_e=J$, as required.
Since $q\le 2k$, this is $O(\log k)$ for $k\ge2$.
\end{proof}

\clearpage
\section{Scope of the Lean 4 verification}\label{app:lean}

An end-to-end, unconditional formal proof of the main theorem has been
verified in Lean~4 with Mathlib as the parameter-free kernel theorem
\texttt{Gap.network\_gap : Gap.NetworkGap} (in \texttt{Gap/Final.lean},
with target specification in \texttt{Gap/FromPanel.lean}). Across 421
Lean modules (9,419 kernel theorem declarations, including
auto-generated declarations), the automated audit accepts only Lean's
three standard logical axioms: propositional extensionality, classical
choice, and quotient soundness. The proofs in the paper do not require
access to the formalization. The Lean~4 code is available at
\url{https://github.com/cao-artifacts/network-coding-gap-lean4}.

\paragraph{The incidence graph and the code.}
For a positive integer $s$, the formal construction takes a field of
order $4096$, an extension of degree $s$, and a generating element.
On the same instance it supplies the two half-label sets on each
side, proves the girth bound $4s$, and identifies the kernel of the
difference of the two interpolation maps with the space of
consistent star assignments. The proof uses the square of the minimal
polynomial in the trace argument. It also checks the change of
variables from the original code to the squared-coordinate
description in Appendix~\ref{app:geometry}.

\paragraph{What is checked in the rank estimate.}
The formal proofs identify the solutions over a grid point with
the group labels, establish the finite-field count, and verify
algebraic identities for the changes of coordinates. The
derivative-loss lemma is checked for a field generated by finitely
many Artin--Schreier roots whose right-hand sides lie in the same
base field, with a discrete valuation and a derivation satisfying
the stated starting bounds. In that proof one minimizes
the pole order over translates by elements of the current subfield.
To establish the required code dimension without formalizing the smooth
projective model and Lipman resolution of Appendix~\ref{app:geometry},
the Lean development carries out a parallel graded-space and
generic-curve valuation proof (described below), connecting these
local differential and boundary estimates directly to the actual
finite-field star code.

\paragraph{Recursive solution and distance.}
One group of proofs checks the linear algebra of the four-component
elimination and recovery, the bounds obtained from the stated
cost and rank recurrences, and the
back substitutions, including the loss from a truncated column.
The fixed-space argument gives the identity
\eqref{eq:rank-identity} for linear maps between finite-dimensional
spaces. The two-stage bound requires a decomposition of the form
proved in Appendix~\ref{app:solver}. A separate group of proofs
checks the rounding in the module counts, uniform sampling among
remaining slots, the bound for a finite adaptive exploration, and
the distance implication of a signed projection. In the end-to-end
assembly, the finite-field operator decomposition and deterministic
greedy wiring (\texttt{Gap/FinalCircuit.lean}, \texttt{Gap/Ready.lean},
\texttt{Gap/Tree.lean}, \texttt{Gap/Bundle.lean}) discharge these
conditions directly on the actual module interfaces.

\paragraph{Exact recovery and rates.}
The formal proof of the algebraic part of Lemma~\ref{lem:repair}
starts with an arbitrary finite square matrix. It finds disjoint
pivot indices, constructs the two-pass correction and proves exact
decoding on at least $R-2\operatorname{rank}(T-I)$ coordinates.
The private-path argument gives the distance and cost bounds.
For an ordered linear program with local causality and exact
decoding, the formalization gives each intersite transmission a fresh
relay and each terminal its own leaf. It checks that there are no loops
or duplicate undirected edges, that the resulting batch can be
pipelined, and that each encoder and decoder admits a linear map on
its local view. A transcript argument for arbitrary deterministic
protocols gives the converse at a unit cut. The routing argument
verifies the path-load count and the equivalence of two descriptions
of routing: allowing a trail to revisit vertices does not improve the
optimum over simple paths, since one can erase cycles without
increasing any load.

For the upper bound in Appendix~\ref{app:flowcut}, the formal
argument constructs the simple path families from inclusion-minimal
connecting edge sets. It proves the separating-functional and
random-distance estimates and takes the supremum over protocols.
Taking the supremum also over connected simple networks with
$k\ge2$ nontrivial pairs gives $\rho(k)\le (80/\log 2)\log k$.

For the lower bound, given an exact, locally causal linear
computation using $P'$ transmissions for $k_s\ge1$ pairs at
distance at least $L>0$,
the compiled graph before bridging has both coding capacities one
and fractional rate at most $(2P'+2k_s)/(k_sL)$. The proof uses
the same physical edges for both claims. To pass to a connected
graph with extra sessions, the formal construction attaches one
nonterminal representative of each component to a common new center
by a bridge and attaches all new leaf pairs to that center. As in
Section~\ref{sec:assembly}, no old pair acquires a new simple path.

\paragraph{Closing the rank bound and the end-to-end theorem.}
Rather than formalizing the smooth projective model and Lipman
resolution directly as in Appendix~\ref{app:geometry}, the Lean~4
development reduces the target \texttt{Gap.NetworkGap} via
\texttt{Gap.Construction.from\_rank} (\texttt{Gap/FromRank.lean}) to
the single finite-field star-code dimension inequality
\[
  s \cdot 2048 \cdot 1984 \cdot N \le s \cdot m + N
\]
for every sufficiently large $s = \ell + 1$, where $K$ is the degree-$s$
extension of $\field_{4096}$, $N = 4096^s(4096^{2s}-1)$, and $m$ is the
$\field_{4096}$-dimension of the actual star code
\texttt{GraphCode.geometricCode t Scalar 2048} for a primitive element
$t$ of $K/\field_{4096}$. The module \texttt{Gap/Final.lean} proves this
inequality unconditionally for all $\ell \ge 1$ by factoring the generic
fiber over an algebraic closure of $K$, constructing grid models and
three families of translates containing all triangle tests, attaching
ray Gauss valuations on the zero and critical rays, summing the
weighted pole orders on a generic curve via
\texttt{SpaceTriangleIndex.lean} and \texttt{GridLawSum.lean}, and
verifying the resulting numerical bound in \texttt{GridNumeric.lean}. Combining this dimension family with
deterministic greedy wiring (in place of the paper's random wiring) and
the exact-recovery, pipelining, and flow--cut formalizations yields
\texttt{Gap.network\_gap : Gap.NetworkGap} directly: there exists
$C>0$ such that for all sufficiently large $k$, there is a simple
connected undirected network on $k$ leaf pairs with both linear (over
$\field_{4096}$) and general coding capacities equal to $1$, positive
fractional routing flow at most $C/\log k$, and
\[
  \frac{\log k}{C} \le \rho_{\mathrm{lin},4096}(k)
  \le \rho(k) \le \frac{80}{\log 2}\log k.
\]

\paragraph{Verification boundary.}
The dependency check (\texttt{Audit.lean}, run by
\texttt{./verify -{}-end-to-end} from an empty build directory with
warnings treated as errors) permits only propositional extensionality,
classical choice, and quotient soundness, and checks directly that
\texttt{Gap.network\_gap} has no universe parameters, no extra
arguments, and exact type \texttt{Gap.NetworkGap}. That rules out
unfilled placeholders, added axioms, and unlinked partial lemmas;
because the formalization uses deterministic greedy wiring and the
graded-space valuation route for the rank bound, individual appendix
constructions in the paper can differ in exposition from their
formalized counterparts while proving the same unconditional theorem.

\end{document}